\documentclass[aps,prd,superscriptaddress,onecolumn,eqsecnum,nofootinbib]{revtex4-2}
\usepackage{amsmath,amssymb,mathtools,bm,mathrsfs}
\usepackage{xcolor}
\usepackage[colorlinks=true,linkcolor=blue,citecolor=blue,urlcolor=blue]{hyperref}
\renewcommand{\thesection}{\Roman{section}}
\newcommand{\dd}{\mathrm{d}}
\newcommand{\D}{\mathrm{D}}
\newcommand{\R}{ {}^3\!R}
\newcommand{\sg}{\mathrm{sg}}
\newcommand{\ug}{\mathrm{ug}}
\newcommand{\ND}{\mathrm{nd}}
\newcommand{\HH}{\mathrm{H}}
\providecommand{\varPhi}{\mathit{\Phi}}
\providecommand{\varDelta}{\mathit{\Delta}}
\newcommand{\weak}{\mathrel{\approx}}
\allowdisplaybreaks[2]

\begin{document}
	
	\title{Scalar-tensor theories from spatially covariant gravity: The spacelike-gradient sector}
	
	\author{Xian Gao}
	\email[Email: ]{gaoxian@mail.sysu.edu.cn}
	\affiliation{School of Physics, Sun Yat-sen University, Guangzhou 510275, China}
	\affiliation{Guangdong Provincial Key Laboratory of Quantum Metrology and Sensing,\\ Sun Yat-sen University, Zhuhai 519082, China}
	
	\author{Jiehao Jiang}
	\affiliation{School of Physics, Sun Yat-sen University, Guangzhou 510275, China}
	
	\author{Yang Yu}
	\email[Email: ]{yuy@tju.edu.cn}
	\affiliation{Center for Joint Quantum Studies and Department of Physics, School of Science, Tianjin University, Tianjin 300350, China}
	
	\begin{abstract}
		Spatially covariant gravity (SCG) provides a natural unitary-gauge description of a generally covariant scalar-tensor theory when the gradient of the scalar field is timelike. When the scalar gradient is spacelike, however, the constant-$\phi$ hypersurfaces are timelike and cannot serve as the spacelike slices of an ordinary Arnowitt--Deser--Misner (ADM) decomposition. In this work, we investigate the spacelike-gradient sector of a covariant correspondence of four quadratic SCG operators by adopting the spatial gauge, defined by $\pounds_n\phi=0$ with respect to the unit timelike ADM normal $n^a$. We establish the geometrical correspondence between the constant-$\phi$ hypersurfaces and the ADM slices and derive the resulting spatial-gauge Lagrangian. Because imposing the spatial-gauge condition directly at the action level can discard an independent field equation, we retain the normal derivative $A\coloneqq\pounds_n\phi$ as an independent variable until the full constraint structure is determined. For a nondegenerate family of coefficients, the Hamiltonian constraint analysis yields four propagating degrees of freedom in the spatial gauge, in contrast to three in the timelike unitary gauge for a representative parameter choice. We further confirm the dynamical nature of the fourth mode by constructing an explicit propagating scalar wave around Minkowski spacetime with a constant spacelike scalar gradient. We then identify the coefficient relation that reproduces shift-symmetric quartic Horndeski theory and analyze the linear model $G_4(X)=B+\gamma X$ in detail. In this case, the retained-$A$ Hamiltonian possesses a physical second-class constraint pair that eliminates the extra mode prior to gauge fixing, leaving three degrees of freedom in the spatial gauge.
	\end{abstract}
	
	\maketitle
	
	\section{Introduction}\label{sec:intro}
	
	Scalar-tensor theories play a central role in both cosmology and
	strong-field tests of gravity, providing a versatile framework for
	modifying General Relativity (GR) by introducing a single
	scalar degree of freedom (DOF) in addition to the two tensor
	polarizations~\cite{Clifton:2011jh,Joyce:2014kja,Berti:2015itd,Koyama:2015vza}.
	
	From a theoretical perspective, a fundamental challenge in extending
	scalar-tensor theories with higher derivatives is to avoid the
	Ostrogradsky instability, which generically introduces an extra
	ghostlike DOF in nondegenerate higher-derivative
	systems~\cite{Ostrogradsky:1850fid,Woodard:2006nt,Woodard:2015zca}.
	For a single scalar field coupled covariantly to gravity, Horndeski theory~\cite{Horndeski:1974wa} (rediscovered as generalized
	Galileons~\cite{Nicolis:2008in,Deffayet:2009wt,Deffayet:2009mn,Deffayet:2011gz,Kobayashi:2011nu}) gives
	the most general Lagrangian whose equations of motion remain second
	order. Subsequent developments revealed that second-order field
	equations are not strictly necessary to evade the Ostrogradsky ghost.
	So long as the kinetic matrix satisfies appropriate degeneracy
	conditions, higher-order equations of motion can still propagate at
	most three DOFs. This realization led to beyond-Horndeski (GLPV)
	theories~\cite{Gleyzes:2014dya,Gleyzes:2014qga,Zumalacarregui:2013pma,Lin:2014jga,Deffayet:2015qwa}
	and the systematic classification of degenerate higher-order
	scalar-tensor (DHOST)
	theories~\cite{Langlois:2015cwa,Langlois:2015skt,Crisostomi:2016tcp,Crisostomi:2016czh,BenAchour:2016fzp,Ezquiaga:2016nqo,Chagoya:2016inc}
	(see Refs.~\cite{Langlois:2018dxi,Kobayashi:2019hrl} for reviews,
	Refs.~\cite{Motohashi:2014opa,Motohashi:2016ftl,Klein:2016aiq,deRham:2016wji,Crisostomi:2017aim,Motohashi:2017eya,Motohashi:2018pxg}
	for general analyses of degeneracy, and
	Refs.~\cite{Bettoni:2013diz,Domenech:2015tca,Takahashi:2017zgr} for
	the role of invertible field transformations).
	
	An alternative and highly efficient approach to constructing healthy higher-derivative scalar-tensor theories is to work within a framework that preserves only spatial diffeomorphism invariance. 
	This also follows from the observation that when the scalar gradient
	is timelike, choosing the unitary gauge $\phi=t$ maps a generally
	covariant scalar-tensor theory (GST) into a spatially covariant gravity (SCG) action, which is built out of
	the geometric quantities of the spacelike constant-$\phi$
	hypersurfaces~\cite{Gao:2014soa,Gao:2014fra} (see also
	Ref.~\cite{Fujita:2015ymn}). 
	The resulting theory is a pure metric theory respecting only spatial covariance.
	From this point of view, the effective field theory
	(EFT) of inflation and dark
	energy~\cite{Creminelli:2006xe,Cheung:2007st,Creminelli:2008wc,Gubitosi:2012hu,Bloomfield:2012ff,Gleyzes:2013ooa,Bloomfield:2013efa,Gleyzes:2014rba}
	as well as Ho\v{r}ava
	gravity~\cite{Horava:2008ih,Horava:2009uw,Blas:2009qj} can be viewed as special cases of SCG theories. 
	The SCG framework was later extended to incorporate
	the velocity of the lapse function~\cite{Gao:2018znj} (see also Ref.~\cite{Lin:2020nro}). 
	
	Conversely, general covariance can be restored via the
	St\"{u}ckelberg trick, mapping SCG
	operators back to their covariant corresponding GST theories. 
	A further spacetime-decomposition of the resulting GST theories yields the ``covariant $3+1$ correspondence''~\cite{Gao:2015xwa,Gao:2020yzr,Hu:2021bbo}.
	A well-known subtlety in this
	correspondence is that theories degenerate in the unitary
	gauge (also known as U-DHOST theories) need not satisfy the full
	covariant degeneracy conditions~\cite{Langlois:2015skt,Langlois:2017mxy}.
	Away from the unitary gauge, an apparent fourth mode can reappear. This extra mode satisfies an elliptic
	equation on constant-time slices and manifests as an instantaneous
	(or ``shadowy'') mode whose dynamical status depends sensitively on
	boundary conditions~\cite{DeFelice:2018ewo,DeFelice:2021hps} (see also
	Refs.~\cite{Blas:2009yd,Blas:2010hb} for earlier discussions in
	Ho\v{r}ava gravity).
	At this point, we emphasize that the instantaneous mode manifests itself when deviating from the unitary gauge, while the GST theory is still in the timelike-gradient sector.
	
	In this work, we address a complementary question: once a covariant correspondence of an SCG action is specified, how do its constraint structure and DOF content
	behave in the spacelike-gradient sector, where
	$X\coloneqq-\frac{1}{2}\nabla_a\phi\nabla^a\phi<0$?
	In fact, configurations with
	spacelike scalar gradients occur naturally in a wide variety of
	physical settings, including static spherically symmetric spacetimes
	and relativistic
	stars~\cite{Kase:2014baa,Kobayashi:2014ida,Saito:2015fza,Babichev:2016jom,Sakstein:2016oel},
	hairy black holes and black hole perturbations with radial scalar
	profiles~\cite{BenAchour:2020wiw,Babichev:2023psy,Mukohyama:2025jzk},
	as well as spatial condensations and broken spatial diffeomorphisms in
	cosmology~\cite{Gruzinov:2004ty,Endlich:2012pz,Kouwn:2014aia,Lin:2015cqa}.

	When $X<0$, however, the hypersurfaces of constant $\phi$ are timelike
	and cannot be identified with the spacelike slices of an ordinary
	Arnowitt--Deser--Misner (ADM)
	decomposition~\cite{Arnowitt:1960es,Arnowitt:1962hi}. Another subtlety is that, since the sign
	of $X$ is diffeomorphism invariant, the timelike- and
	spacelike-gradient sectors cannot be linked by a coordinate
	transformation of a single field configuration. Consequently, the
	unitary-gauge constraint count in the $X>0$ sector does not by itself
	determine the number of propagating DOFs when $X<0$.
	
	In the timelike-gradient sector, one of the advantages of the unitary
	gauge is that it significantly simplifies both the Lagrangian and the
	subsequent constraint analysis.
	Based on this observation, to analyze the spacelike-gradient sector within a standard spacelike
	ADM foliation, one may employ the ``spatial gauge'' introduced in
	Ref.~\cite{Gao:2018izs}, in which the unit timelike ADM normal $n^a$ is
	chosen to be tangent to the constant-$\phi$ hypersurfaces, so that
	$\pounds_n\phi=0$. In the spatial gauge, the scalar field carries no normal
	derivative and only spatial gradients survive. 
	Unlike in the unitary
	gauge, however, the ADM slices and the constant-$\phi$ hypersurfaces
	are now distinct, so the intrinsic and extrinsic geometry of the latter
	must be decomposed with respect to the former to identify all metric
	kinetic terms in the action. Crucially, the vanishing of
	$\pounds_n\phi$ does not by itself remove any extra higher-derivative
	DOF. 
	
	Moreover, once a spatial coordinate is adapted to the scalar field
	(e.g., $z=\phi$), the spatial-gauge condition $\pounds_n\phi=0$ fixes a
	metric component, namely the longitudinal shift $N^z=0$. As established
	in general studies of gauge fixing at the action
	level~\cite{Motohashi:2016prk}, imposing such a condition directly in
	the action can discard an independent equation of motion. To perform a
	consistent Dirac--Bergmann Hamiltonian
	analysis~\cite{Dirac:1950pj,Dirac:1951zz,Dirac:1958sq,Dirac:1958sc,Anderson:1951ta},
	one must therefore retain the normal derivative variable
	$A\coloneqq\pounds_n\phi$ until the complete constraint structure has
	been established.\footnote{A related Hamiltonian analysis of SCG with an auxiliary scalar field was recently studied in Ref.~\cite{Zhu:2025bcu}. We emphasize that in this work the scalar field is no longer an independent variable after (spatial-) gauge fixing, in contrast to the auxiliary scalar field in Ref.~\cite{Zhu:2025bcu}.}
	
	In this paper, we carry out this program for a covariant correspondence of
	four quadratic SCG operators with $X$-dependent coefficients. After deriving the geometrical correspondence between the constant-$\phi$ hypersurfaces and the ADM slices and obtaining the quadratic spatial-gauge Lagrangian, we perform a detailed ``retained-$A$'' Hamiltonian constraint analysis of two representative branches in order to distinguish constraints that merely enforce the spatial gauge from those that genuinely eliminate a physical DOF. Specifically, we examine two cases:
	\begin{itemize}
		\item First, we
		examine a nondegenerate family and show that it propagates four DOFs in
		the spatial gauge, whereas a specific member of the same covariant
		theory has only three DOFs in the timelike unitary gauge. We verify that the fourth DOF corresponds to a genuine dynamical mode by constructing an explicit propagating scalar wave around Minkowski
		spacetime with a constant spacelike scalar gradient.
		\item Second, we identify the coefficient relation that reproduces shift-symmetric quartic Horndeski theory~\cite{Horndeski:1974wa} and work out the linear model $G_4(X)=B+\gamma X$ in detail. In this branch, the
		retained-$A$ Hamiltonian exhibits a primary constraint $p_A\weak0$
		paired with a secondary constraint $\chi\weak0$ forming a physical
		second-class pair. Eliminating $(A,p_A)$ prior to the final gauge
		fixing leaves three DOFs, and imposing the spatial gauge subsequently
		fixes the residual time diffeomorphism on the metric phase space via a
		first-order differential equation for the lapse. 
	\end{itemize}  
	Throughout this work, we restrict our attention to propagating DOFs in the nondegenerate regime where the relevant kinetic matrices are invertible and the constraint brackets do not vanish.
	
	The paper is organized as follows. In Sec.~\ref{sec:corr}, we introduce
	the covariant correspondence of the quadratic SCG Lagrangian, derive the
	geometrical correspondence between the constant-$\phi$ hypersurfaces
	and the ADM slices in the spatial gauge, and obtain the resulting
	spatial-gauge Lagrangian. In Sec.~\ref{sec:ham}, we set up the retained-$A$ Hamiltonian formulation, carry out the constraint analysis for the nondegenerate four-DOF family, contrast it with the timelike
	unitary-gauge count, and exhibit an explicit propagating scalar
	excitation on flat spacetime. In Sec.~\ref{sec:three}, we identify the Horndeski coefficient relation, analyze the constraint mechanism of the linear model $G_4(X)=B+\gamma X$ in the spatial gauge, and compare the two reductions side by side. Section~\ref{sec:conclusion} summarizes our
	results.
	
	\emph{Conventions}.---We adopt the metric signature $(-,+,+,+)$ and the
	curvature convention $[\nabla_a,\nabla_b]V^c=R^c{}_{dab}V^d$, with the
	Ricci tensor defined by $R_{ab}=R^c{}_{acb}$. Indices $a,b,c,\dots$ denote four-dimensional spacetime indices (while Greek indices $\mu,\nu,\dots$ are used for four-dimensional coordinate components), whereas $i,j,k,\dots$ denote three-dimensional spatial indices. The
	four-dimensional Ricci tensor and scalar are denoted by $R_{ab}$ and
	$R$, while the three-dimensional Ricci tensor and scalar on the spatial
	hypersurfaces are denoted by $\R_{ij}$ and $\R$, respectively.

	\section{Correspondence in the spatial gauge}\label{sec:corr}
	
	\subsection{Geometry of the spatial gauge}\label{sec:geometry}
	
	Let us consider a standard ADM foliation
	of spacetime into spacelike hypersurfaces $\Sigma_t$ with future-directed
	unit timelike normal vector $n^a$ (with $n_a n^a=-1$) and induced spatial metric
	$h_{ab}\coloneqq g_{ab}+n_a n_b$. With respect to this foliation, a
	nonvanishing, non-null scalar gradient $\nabla_a\phi$ decomposes into
	its normal (i.e., temporal) and spatial parts as
	\begin{equation}
		\nabla_a\phi=-A n_a+p_a,
		\label{eq:gradientSplit}
	\end{equation}
	where $A\coloneqq\pounds_n\phi=n^a\nabla_a\phi$ is the Lie derivative
	of $\phi$ along $n^a$ and $p_a\coloneqq h_a{}^b\nabla_b\phi=\D_a\phi$
	is the projected spatial derivative compatible with $h_{ab}$. Denoting
	$s\coloneqq p_a p^a$, the canonical kinetic term
	$X\coloneqq-\frac{1}{2}\nabla_a\phi\nabla^a\phi$ takes the form
	$X=\frac{1}{2}(A^2-s)$.
	
	Independent of the ADM slicing, the hypersurfaces of constant $\phi$
	define a second local foliation of spacetime. Following the notation
	of Ref.~\cite{Hu:2021bbo}, we distinguish $n^a$ from the unit normal
	to the constant-$\phi$ hypersurfaces,
	\begin{equation}
		u_a\coloneqq\epsilon\frac{\nabla_a\phi}{\sqrt{2|X|}},
		\label{eq:scalarNormal}
	\end{equation}
	which satisfies $u_a u^a=\epsilon$, with $\epsilon=-1$ for a timelike
	gradient ($X>0$) and $\epsilon=+1$ for a spacelike gradient ($X<0$).
	When $X>0$, setting $p_a=0$ with the orientation $A>0$ aligns
	$n^a=u^a$, bringing the ADM slices into coincidence with the
	constant-$\phi$ hypersurfaces and recovering the unitary gauge
	$\phi=t$.
	
	When $X<0$, the constant-$\phi$ hypersurfaces are timelike and
	distinct from $\Sigma_t$. The spatial gauge~\cite{Gao:2018izs} is then
	defined by aligning the ADM normal $n^a$ to be tangent to the
	constant-$\phi$ hypersurfaces:
	\begin{equation}
		A=0,\qquad \text{i.e.,}\qquad \pounds_n\phi=0.
		\label{eq:spatialGaugeDefinition}
	\end{equation}
	Under this condition, $\nabla_a\phi=p_a$ and $s=-2X>0$, while $u^a$ is
	a unit spacelike vector lying wholly within $\Sigma_t$ and orthogonal
	to $n^a$ ($n^a u_a=0$). The intersection of $\Sigma_t$ with each
	constant-$\phi$ hypersurface is therefore a spacelike two-surface
	orthogonal to both $n^a$ and $u^a$. Evolution along $n^a$ stays within
	a fixed constant-$\phi$ hypersurface, while spatial gradients of $\phi$
	persist on $\Sigma_t$. Because the two foliations do not coincide, the
	extrinsic geometry of the constant-$\phi$ hypersurfaces acquires
	components along $n^a$ and contributes nontrivially to the metric
	kinetic structure of the ADM Lagrangian.
	
	In terms of the ADM lapse $N$ and shift $N^i$, the normal derivative
	$A$ reads
	\begin{equation}
		A=\frac{\partial_t\phi-N^i\D_i\phi}{N}.
		\label{eq:normalVsCoordinateTime}
	\end{equation}
	Notice that Eq.~\eqref{eq:spatialGaugeDefinition} is generally distinct
	from $\partial_t\phi=0$. Locally, choosing the spatial gauge amounts to
	selecting a time function $t$ with timelike gradient satisfying
	$\nabla^a\phi\nabla_a t=0$, which can always be constructed by
	integrating along the integral curves of $\nabla^a\phi$ from a
	transverse hypersurface. Once a spatial
	coordinate is adapted to the scalar field by setting $z=\phi$,
	Eq.~\eqref{eq:spatialGaugeDefinition} simply fixes the longitudinal
	shift to $N^z=0$. As we will analyze in Sec.~\ref{sec:ham}, imposing
	such a metric gauge condition directly at the action level can discard
	an independent field equation~\cite{Motohashi:2016prk}, so $A$ must be
	retained in the variational principle until the complete constraint
	structure is identified.
	
	\subsection{Covariant correspondence of the quadratic SCG action}
	
	As our starting point, we
	consider the quadratic SCG
	Lagrangian~\cite{Gao:2014soa}
	\begin{equation}
		\mathcal{L}_{\rm SCG}=d_1(X)\R+d_2(X)K_{ij}K^{ij}
		+d_3(X)K^2+d_4(X)a_i a^i,
		\label{eq:scg}
	\end{equation}
	where $\R$ is the three-dimensional Ricci scalar of $\Sigma_t$, $K_{ij}$ and $a_{i}$ are the extrinsic
	curvature and acceleration associated with the ADM foliation defined by
	$K_{ij}\coloneqq\frac{1}{2}\pounds_n h_{ij}$ and
	$a_i\coloneqq\D_i\ln N$, respectively. In the
	unitary gauge $\phi=t$, one has $X=1/(2N^2)$, so the coefficients
	$d_I(X)$ ($I=1,\dots,4$) are functions of the lapse $N$ alone (for
	shift-symmetric couplings without explicit $t$ dependence).
	
	To map Eq.~\eqref{eq:scg} to a generally covariant scalar-tensor theory valid for either sign of $X\ne0$~\cite{Gao:2020yzr,Hu:2021bbo}, we introduce the shorthand
	$\phi_a\coloneqq\nabla_a\phi$ and
	$\varPhi_{ab}\coloneqq\nabla_a\nabla_b\phi$, together with the
	projector onto the constant-$\phi$ hypersurfaces,
	\begin{equation}
		P^{ab}\coloneqq g^{ab}+\frac{\phi^a\phi^b}{2X}.
	\end{equation}
	It is convenient to define the projected contractions of the scalar
	Hessian,
	\begin{equation}
		T\coloneqq P^{ab}\varPhi_{ab},\qquad
		S\coloneqq P^{ac}P^{bd}\varPhi_{ab}\varPhi_{cd},
	\end{equation}
	as well as $W_a\coloneqq\varPhi_{ab}\phi^b$ and
	$Z\coloneqq\phi^a W_a$. 
	
	In terms of these covariant building blocks, we
	construct the four operators
	\begin{equation}
		\begin{aligned}
			\mathcal O_1&\coloneqq R+\frac{R_{ab}\phi^a\phi^b}{X}
			+\frac{S-T^2}{2X},\\
			\mathcal O_2&\coloneqq\frac{S}{2X},\\
			\mathcal O_3&\coloneqq\frac{T^2}{2X},\\
			\mathcal O_4&\coloneqq\frac{P^{ab}W_a W_b}{4X^2},
		\end{aligned}
		\label{eq:operators}
	\end{equation}
	and define the covariant correspondence of Eq.~\eqref{eq:scg} by the action
	\begin{equation}
		S_{\rm cov}\coloneqq\int\dd^4x\sqrt{-g}\,
		\sum_{I=1}^4d_I(X)\mathcal O_I .
		\label{eq:covaction}
	\end{equation}
	For a timelike scalar gradient ($X>0$), fixing the unitary gauge
	$\phi=t$ maps $\mathcal O_1,\dots,\mathcal O_4$ directly back to $\R$,
	$K_{ij}K^{ij}$, $K^2$, and $a_i a^i$,
	respectively. Because the
	operators~\eqref{eq:operators} depend rationally on $X$,
	Eq.~\eqref{eq:covaction} fixes an unambiguous continuation to the
	spacelike-gradient sector ($X<0$), including the relative sign flips
	between the two sectors. In what follows, Eq.~\eqref{eq:covaction}
	serves as the defining covariant theory, while the unit
	normal~\eqref{eq:scalarNormal} is used to express its $3+1$ geometry.
	
	\subsection{Basic geometrical correspondence}\label{sec:basicGeometry}
	
	We now express the intrinsic and extrinsic geometry of the
	constant-$\phi$ hypersurfaces in terms of the ADM variables of
	$\Sigma_t$. Throughout this subsection, spatial indices $i,j,\dots$
	denote components projected onto $\Sigma_t$, while an index $\bm n$
	indicates contraction with the normal vector $n^a$.
	
	Let us denote the spatial Hessian of the scalar field by
	\begin{equation}
		H_{ij}\coloneqq\D_i\D_j\phi,
	\end{equation}
	with contractions $H_\phi\coloneqq h^{ij}H_{ij}$ and
	$\sigma\coloneqq H_{ij}p^i p^j$. Within the ADM slice $\Sigma_t$ and using $s=p_i p^i$, the
	projector orthogonal to $p_i$ is
	\begin{equation}
		P_i{}^j\coloneqq\delta_i{}^j-\frac{p_i p^j}{s}, 
	\end{equation}
	which projects onto the spacelike two-surface formed by the
	intersection of $\Sigma_t$ and a constant-$\phi$ hypersurface. Using
	$P_i{}^j$, we define the two-surface projections
	\begin{equation}
		\overline H_{ij}\coloneqq P_i{}^k P_j{}^l H_{kl},\qquad
		\tau\coloneqq P^{ij}H_{ij}=H_\phi-\frac{\sigma}{s}.
	\end{equation}
	For later convenience, we define the projected spatial vectors $\overline w_i\coloneqq P_i{}^j H_{jk}p^k$ and $\overline v_i\coloneqq P_i{}^j K_{jk}p^k$, and the scalars $Q\coloneqq K_{ij}p^i p^j$ and $b\coloneqq a_i p^i$ as shorthand.

	Before imposing the spatial gauge, it is instructive to write down the
	general $3+1$ decomposition of the scalar Hessian
	$\varPhi_{ab}=\nabla_a\nabla_b\phi$ for an arbitrary
	$A=\pounds_n\phi$. Using $\nabla_a n_b=K_{ab}-n_a a_b$ together with
	Eq.~\eqref{eq:gradientSplit}, we find~\cite{Gao:2018izs}
	\begin{equation}
		\begin{aligned}
			\varPhi_{\bm n\bm n}&=v,\\
			\varPhi_{\bm n i}&=d_i-K_{ij}p^j,\\
			\varPhi_{ij}&=H_{ij}-A K_{ij},
		\end{aligned}
		\label{eq:generalHessian}
	\end{equation}
	where $v\coloneqq\pounds_n A-b$ and $d_i\coloneqq\D_i A$. Notice in
	particular that the normal-normal projection
	$\varPhi_{\bm n\bm n}=\pounds_n A-b$ contains the velocity
	$\pounds_n A$. This dependence is precisely why imposing $A=0$
	prematurely at the action level hides the canonical momentum conjugate
	to $A$ and necessitates the retained-$A$ analysis of Sec.~\ref{sec:ham}.
	
	Now let us specialize to the spatial
	gauge~\eqref{eq:spatialGaugeDefinition}, where $A=0$ holds throughout
	spacetime so that both $d_i$ and $\pounds_n A$ vanish. 
	The normalization factor $(2|X|)^{-1/2}$ then reduces to $s^{-1/2}$ (in contrast to the unitary gauge, where $(2|X|)^{-1/2}=N$ is the ADM lapse), and the unit normal to the constant-$\phi$ hypersurfaces becomes $u_a=p_a/\sqrt s$. Following Ref.~\cite{Hu:2021bbo}, we use an
	overscript ``$u$'' to denote geometric quantities associated with the
	constant-$\phi$ foliation. In the spatial gauge ($\epsilon=+1$), the
	induced metric on the constant-$\phi$ hypersurfaces is given by
	\begin{equation}
		\overset{u}{h}_{ab}\coloneqq g_{ab}-\epsilon u_a u_b
		=h_{ab}-n_a n_b-\frac{p_a p_b}{s},
		\label{eq:metricDictionary}
	\end{equation}
	whose ADM projections read $\overset{u}{h}_{\bm n\bm n}=-1$,
	$\overset{u}{h}_{\bm n i}=0$, and
	$\overset{u}{h}_{ij}=P_{ij}=h_{ij}-p_i p_j/s$. As expected for timelike
	hypersurfaces, $\overset{u}{h}_{ab}$ carries Lorentzian signature.
	Meanwhile, Eq.~\eqref{eq:generalHessian} reduces on $A=0$ to
	\begin{equation}
		\varPhi_{ab}=H_{ab}+2n_{(a}K_{b)c}p^c-b n_a n_b,
		\label{eq:hessianDictionary}
	\end{equation}
	with ADM components $\varPhi_{\bm n\bm n}=-b$,
	$\varPhi_{\bm n i}=-K_{ij}p^j$, and $\varPhi_{ij}=H_{ij}$.
	
	For either sign of $X$, the extrinsic curvature and acceleration of the
	constant-$\phi$ hypersurfaces are defined by
	\begin{equation}
		\overset{u}{K}_{ab}\coloneqq P_a{}^c P_b{}^d\nabla_c u_d
		=\frac{\epsilon}{\sqrt{2|X|}}P_a{}^c P_b{}^d\varPhi_{cd},
		\label{eq:realGeometry}
	\end{equation}
	and $\overset{u}{a}_a\coloneqq u^b\nabla_b u_a=P_a{}^b W_b/(2|X|)$.
	Substituting Eqs.~\eqref{eq:metricDictionary}
	and~\eqref{eq:hessianDictionary} into these definitions yields the
	spatial-gauge projections
	\begin{equation}
		\begin{aligned}
			\overset{u}{K}_{\bm n\bm n}&=-\frac{b}{\sqrt s},\\
			\overset{u}{K}_{\bm n i}&=-\frac{\overline v_i}{\sqrt s},\\
			\overset{u}{K}_{ij}&=\frac{\overline H_{ij}}{\sqrt s},\\
			\overset{u}{K}&=\frac{\tau+b}{\sqrt s},
		\end{aligned}
		\label{eq:KaDictionary}
	\end{equation}
	and $\overset{u}{a}_{\bm n}=-Q/s$, $\overset{u}{a}_i=\overline w_i/s$.
	From Eq.~\eqref{eq:KaDictionary}, it is already clear that even though
	$\pounds_n\phi=0$, $K_{ij}$ (i.e., the velocity of the spatial metric) still enters both the
	mixed extrinsic curvature $\overset{u}{K}_{\bm n i}$ (through
	$\overline v_i$) and the normal acceleration $\overset{u}{a}_{\bm n}$
	(through $Q$). Contracting with $\overset{u}{h}{}^{ab}$ gives
	\begin{equation}
		\begin{aligned}
			\overset{u}{K}_{ab}\overset{u}{K}^{ab}
			&=\frac{b^2-2\overline v_i\overline v^i+
				\overline H_{ij}\overline H^{ij}}{s},\\
			\overset{u}{a}_a\overset{u}{a}{}^a
			&=\frac{\overline w_i\overline w^i-Q^2}{s^2},
		\end{aligned}
		\label{eq:geometricContractions}
	\end{equation}
	where the minus signs in front of $\overline v_i\overline v^i$ and
	$Q^2$ reflect the Lorentzian signature of the timelike constant-$\phi$ hypersurfaces.
	
	Finally, to express the intrinsic scalar curvature $\overset{u}{R}$ of
	the constant-$\phi$ hypersurfaces in ADM variables, we apply the Gauss
	relation for $u_a$,
	\begin{equation}
		\begin{aligned}
			\overset{u}{R}_{ab}
			&=P_a{}^c P_b{}^d P^{ef}R_{ecfd}
			+\epsilon\left(\overset{u}{K}\overset{u}{K}_{ab}
			-\overset{u}{K}_a{}^c\overset{u}{K}_{cb}\right),\\
			\overset{u}{R}
			&=R-2\epsilon R_{ab}u^a u^b
			+\epsilon\left[(\overset{u}{K})^2
			-\overset{u}{K}_{ab}\overset{u}{K}^{ab}\right].
		\end{aligned}
		\label{eq:scalarGauss}
	\end{equation}
	Substituting Eqs.~\eqref{eq:KaDictionary}
	and~\eqref{eq:geometricContractions} with $\epsilon=+1$ gives
	\begin{equation}
		\overset{u}{R}\big|_{\sg}
		=R-\frac{2}{s}R_{ij} p^i p^j
		+\frac{\tau^2+2\tau b-\overline H_{ij}\overline H^{ij}
			+2\overline v_i\overline v^i}{s},
		\label{eq:curvatureDictionary}
	\end{equation}
	where $R_{ij}$ denotes the spatial projection of the
	four-dimensional Ricci tensor (not the spatial Ricci tensor $\R_{ij}$). Recalling the standard ADM
	decompositions
	\begin{equation}
		\begin{aligned}
			R&=\R+K_{ij}K^{ij}+K^2+2\pounds_n K
			-2\D_i a^i-2a_i a^i,\\
			R_{ij}&=\R_{ij}+\pounds_n K_{ij}+K K_{ij}
			-2K_{ik}K^k{}_j-\D_i a_j-a_i a_j,
		\end{aligned}
		\label{eq:ADMRicci}
	\end{equation}
	we see that $\overset{u}{R}\big|_{\sg}$ contains normal derivatives
	$\pounds_n K$ and $\pounds_n K_{ij}$, which can be reduced to
	first-order kinetic terms by integration by parts.
	
	\subsection{The quadratic Lagrangian in the spatial gauge}
	
	We are now ready to apply the geometrical relations above to the four covariant operators in Eq.~\eqref{eq:operators}. For either sign of
	$X\ne0$, they are related to the geometry of the constant-$\phi$ hypersurfaces by
	\begin{equation}
		(\mathcal O_1,\mathcal O_2,\mathcal O_3,\mathcal O_4)
		=\left(\overset{u}{R},
		-\epsilon\overset{u}{K}_{ab}\overset{u}{K}^{ab},
		-\epsilon(\overset{u}{K})^2,
		\overset{u}{a}_a\overset{u}{a}{}^a\right).
		\label{eq:operatorGeometry}
	\end{equation}
	For $X>0$ ($\epsilon=-1$), Eq.~\eqref{eq:operatorGeometry} reproduces
	the original SCG building blocks in Eq.~\eqref{eq:scg}. For $X<0$
	($\epsilon=+1$), the signs of $\mathcal O_2$ and $\mathcal O_3$ are
	reversed. Using Eq.~\eqref{eq:geometricContractions}, the spatial-gauge
	forms of $\mathcal O_2$, $\mathcal O_3$, and $\mathcal O_4$ follow
	immediately:
	\begin{equation}
		\begin{aligned}
			\mathcal O_2\big|_{\sg}&=
			\frac{2\overline v_i\overline v^i-\overline H_{ij}\overline H^{ij}-b^2}{s},\\
			\mathcal O_3\big|_{\sg}&=-\frac{(\tau+b)^2}{s},\\
			\mathcal O_4\big|_{\sg}&=
			\frac{\overline w_i\overline w^i-Q^2}{s^2}.
		\end{aligned}
		\label{eq:dictionary}
	\end{equation}
	Clearly, $\overline v_i$ and $Q$ carry time derivatives of the spatial
	metric, whereas $\overline H_{ij}$, $\tau$, and $\overline w_i$ involve
	only spatial derivatives. Imposing $\pounds_n\phi=0$ thus leaves
	nontrivial metric kinetic terms inherited from the scalar-Hessian
	operators.
	
	To bring the curvature contribution $d_1(X)\mathcal O_1$ into a
	standard first-order ADM form, we denote $f\coloneqq d_1(X)$ and
	$f_X\coloneqq\dd f/\dd X$. On the spatial-gauge surface,
	$\pounds_n p_i=0$ and $\pounds_n h^{ij}=-2K^{ij}$, which imply
	$\pounds_n s=-2Q$, $\pounds_n X=Q$, and $\D_i X=-H_{ij}p^j$. The normal
	derivatives of $K_{ij}$ in
	Eqs.~\eqref{eq:curvatureDictionary}--\eqref{eq:ADMRicci} therefore
	combine into
	\begin{equation}
		2\pounds_n K-\frac{2p^i p^j}{s}\pounds_n K_{ij}
		=2\pounds_n\left(K-\frac{Q}{s}\right)
		-\frac{8(K_{ij}p^j)(K^{ik}p_k)}{s}+\frac{4Q^2}{s^2}.
		\label{eq:normalIBPdictionary}
	\end{equation}
	Denoting equality of Lagrangians up to total divergences in the action by $\simeq$, and
	integrating by parts via $f\pounds_n F\simeq-(fK+\pounds_n f)F$ and
	$f\D_i V^i\simeq-(\D_i f+f a_i)V^i$ (as in Ref.~\cite{Hu:2021bbo}), we
	obtain
	\begin{align}
		f\mathcal O_1\big|_{\sg}\simeq{}&
		f\left(\R+K_{ij}K^{ij}-K^2-\frac{2\R_{ij}p^i p^j}{s}
		+\frac{\tau^2-\overline H_{ij}\overline H^{ij}
			-2\overline v_i\overline v^i}{s}\right)\nonumber\\
		&-2f_X\left(K-\frac{Q}{s}\right)Q
		-2\left(f_X+\frac{f}{s}\right)\overline w^i a_i.
		\label{eq:curvatureIBP}
	\end{align}
	
	Combining Eq.~\eqref{eq:curvatureIBP} with Eq.~\eqref{eq:dictionary},
	we arrive at the quadratic spatial-gauge Lagrangian
	\begin{equation}
		\mathcal{L}_{\sg}\simeq\mathcal{L}_K+U+\mathcal A^i a_i
		-\frac{d_2+d_3}{s}b^2,
		\label{eq:generalSG}
	\end{equation}
	where the kinetic part, potential part, and linear acceleration
	coefficient are given by
	\begin{align}
		\mathcal{L}_K&=f(K_{ij}K^{ij}-K^2)
		-2f_X\left(K-\frac{Q}{s}\right)Q
		+\frac{2(d_2-f)}{s}\overline v_i\overline v^i
		-\frac{d_4}{s^2}Q^2,\label{eq:generalK}\\
		U&=f\R-\frac{2f}{s}\R_{ij}p^i p^j
		+\frac{f-d_3}{s}\tau^2
		-\frac{f+d_2}{s}\overline H_{ij}\overline H^{ij}
		+\frac{d_4}{s^2}\overline w_i\overline w^i,\\
		\mathcal A^i&=-2\left(f_X+\frac{f}{s}\right)\overline w^i
		-\frac{2d_3}{s}\tau p^i .
	\end{align}
	Several useful covariant and spatial curvature identities employed in
	simplifying these expressions are collected in Appendix~\ref{app:legendre}.
	Notice in particular that when $d_1=f(X)$, $d_2=-d_3=f-2Xf_X$, and
	$d_4=0$, both the $b^2$ and $\mathcal A^i a_i$ terms cancel (after
	integrating by parts), reproducing the spatial-gauge form of
	shift-symmetric quartic Horndeski
	theory~\cite{Horndeski:1974wa,Deffayet:2011gz,Kobayashi:2011nu,Gao:2018izs}.
	
	\section{Extra degrees of freedom in the spatial gauge}\label{sec:ham}
	
	Although the spatial-gauge Lagrangian~\eqref{eq:generalSG} contains
	only first-order time derivatives of the spatial metric, its kinetic
	structure alone does not determine the number of propagating degrees
	of freedom. As emphasized in Ref.~\cite{Motohashi:2016prk}, imposing
	a gauge condition directly at the level of the action can discard an
	independent equation of motion. In this section, we first set up a Hamiltonian formulation that retains this equation prior to imposing the spatial gauge, and then perform a Hamiltonian constraint analysis for a nondegenerate family of coefficients to exhibit the
	extra dynamical degree of freedom in the spacelike-gradient sector.
	
	\subsection{Hamiltonian formulation with retained $A$}
	
	Locally, whenever $\D_i\phi\ne0$ (which holds automatically in the spacelike-gradient sector $X<0$, where $s=A^2-2X>0$), we may adapt one spatial coordinate to the scalar field by setting $z=\phi$, while denoting
	the remaining two spatial coordinates by $x^{\mathsf{a}}$
	($\mathsf{a}=1,2$). Equation~\eqref{eq:normalVsCoordinateTime} then
	reduces to
	\begin{equation}
		A=-\frac{N^z}{N},
		\label{eq:ANz}
	\end{equation}
	so that the spatial gauge $A=0$ simply corresponds to $N^z=0$. Rather
	than setting $N^z=0$ directly in the action, we retain $A$ as an
	independent configuration variable in place of the longitudinal shift
	via $N^z=-NA$, thereby keeping track of the field equation associated
	with $N^z$.
	
	Notice that fixing the spatial coordinate $z=\phi$ in the action is
	completely legitimate and loses no equations of motion. Under the
	variational convention
	$\delta S=\int\dd^4x\sqrt{-g}\,(\mathcal E^{ab}\delta g_{ab}
	+\mathcal E_\phi\delta\phi)$, spacetime diffeomorphism invariance
	implies the covariant Noether identity
	\begin{equation}
		-2\nabla_a\mathcal E^{ab}+\mathcal E_\phi\nabla^b\phi=0.
		\label{eq:covNoether}
	\end{equation}
	Whenever $\nabla_a\phi\ne0$ and all metric equations
	$\mathcal E^{ab}=0$ are retained, the scalar equation
	$\mathcal E_\phi=0$ follows identically from Eq.~\eqref{eq:covNoether}.
	By contrast, imposing $A=0$ fixes a metric component ($N^z=0$), so
	varying the gauge-fixed action no longer yields the functional
	derivative $\delta S/\delta A$ of the retained action with respect to
	$A$. As shown in Appendix~\ref{app:noether}, when all remaining
	equations of motion hold on $A=0$, the residual Noether identity only
	enforces
	\begin{equation}
		\partial_i\!\left(Np^i\frac{\delta S}{\delta A}\right)=0.
		\label{eq:missingequation}
	\end{equation}
	Because Eq.~\eqref{eq:missingequation} determines $\delta S/\delta A$
	only up to an arbitrary integration function constant along the integral curves of
	$p^i$, it does not by itself guarantee $\delta S/\delta A=0$. One
	must therefore retain $A$ in the variational principle and enforce
	$\delta S/\delta A=0$ before restricting to the spatial-gauge surface.
	
	With $z=\phi$ and $N^z=-NA$, the retained action depends on the 10
	configuration variables
	\begin{equation}
		\{\Phi^I\}\coloneqq\{N,\,N^{\mathsf{a}},\,A,\,h_{ij}\}
		\qquad(\mathsf{a}=1,2),
	\end{equation}
	whose conjugate momenta we denote by
	$\{\Pi_I\}\coloneqq\{\pi_N,\,\pi_{\mathsf{a}}^{(N)},\,p_A,\,\pi^{ij}\}$,
	spanning a 20-dimensional extended phase space per spatial point.
	In the examples studied below, we rewrite the retained-$A$ action (up
	to total divergences) in the form
	$S=\int\dd t\,\dd^3x\,Nq\,\mathcal{L}_0$ (with $q\coloneqq\sqrt h$),
	where the Lagrangian $\mathcal{L}_0$ depends on the time derivatives
	only through $K_{ij}$ and $v\coloneqq\pounds_n A-a_i p^i$, and has no
	other dependence on $N$, $N^{\mathsf{a}}$, or $a_i$. The momenta conjugate to $N$ and
	$N^{\mathsf{a}}$ then vanish identically, yielding the three primary
	constraints
	\begin{equation}
		\pi_N\weak0,\qquad \pi_{\mathsf{a}}^{(N)}\weak0,
		\label{eq:primaryN}
	\end{equation}
	where $\weak$ denotes weak equality on the constraint surface, while
	the momenta conjugate to $h_{ij}$ and $A$ are given by
	\begin{equation}
		\pi^{ij}=\frac{q}{2}\frac{\partial\mathcal{L}_0}{\partial K_{ij}},
		\qquad
		p_A=q\frac{\partial\mathcal{L}_0}{\partial v}.
	\end{equation}
	Let
	\begin{equation}
		\mathcal C_i\coloneqq-2h_{ij}\D_k\pi^{jk}
	\end{equation}
	denote the standard weight-one spatial momentum constraint density,
	and define the Legendre transform
	\begin{equation}
		h_0\coloneqq2\pi^{ij}K_{ij}+p_A v-q\mathcal{L}_0.
	\end{equation}
	When the Legendre transformation between $(K_{ij},v)$ and $(\pi^{ij},p_A)$ is
	invertible, no further primary constraints arise. Performing the
	Legendre transformation and integrating by parts using
	$p_A N a_i p^i=p_A p^i\partial_i N\simeq-N\partial_i(p_A p^i)$ gives
	the canonical and total Hamiltonians
	\begin{align}
		H_{\rm c}&=\int\dd^3x\big(N\widehat{\mathcal H}+N^{\mathsf{a}}\mathcal H_{\mathsf{a}}\big),
		\qquad
		H_{\rm T}=H_{\rm c}+\int\dd^3x\big(\lambda_N\pi_N+\lambda^{\mathsf{a}}\pi_{\mathsf{a}}^{(N)}\big),
		\label{eq:retainedH}\\
		\widehat{\mathcal H}
		&=h_0-\partial_i(p_A p^i)-A(\mathcal C_z+p_A\partial_z A),
		\qquad
		\mathcal H_{\mathsf{a}}=\mathcal C_{\mathsf{a}}+p_A\partial_{\mathsf{a}} A,
		\label{eq:retainedconstraints}
	\end{align}
	where $\lambda_N$ and $\lambda^{\mathsf{a}}$ are undetermined Lagrange
	multipliers. Requiring time preservation of the primary
	constraints~\eqref{eq:primaryN} with respect to $H_{\rm T}$ generates
	three secondary constraints:
	\begin{equation}
		\pi_N\weak0,\quad \pi_{\mathsf{a}}^{(N)}\weak0
		\quad\Longrightarrow\quad
		\widehat{\mathcal H}\weak0,\quad \mathcal H_{\mathsf{a}}\weak0.
		\label{eq:residualchain}
	\end{equation}
	When the Legendre transformation for $(K_{ij},v)$ is degenerate, additional
	primary and secondary constraints arise before eliminating $A$, as we
	will analyze in Sec.~\ref{sec:three}.
	
	Because the coordinate condition $z=\phi$ has been imposed, the
	retained action remains invariant under residual spacetime
	diffeomorphisms generated by vector fields $\xi^\mu$ satisfying
	$\xi^z=0$. Under such transformations, $A$ transforms as
	\begin{equation}
		\delta A=\xi^0\dot A+\xi^{\mathsf{a}}\partial_{\mathsf{a}} A+Np^i\partial_i\xi^0.
		\label{eq:deltaA}
	\end{equation}
	On the spatial-gauge surface $A=0$, preserving the gauge requires
	$p^i\partial_i\xi^0=0$, which restricts the time-reparameterization
	parameter $\xi^0$ to be constant along the integral curves of $p^i$.
	Throughout this paper, we denote the Poisson bracket of two
	phase-space functionals by $[F,G]$. For an invertible Legendre transformation,
	the residual Noether identities derived in Appendix~\ref{app:noether}
	imply that the smeared secondary constraints
	$\widehat{\mathcal H}[u]\coloneqq\int\dd^3x\,u\widehat{\mathcal H}$
	and $\mathcal H[\eta]\coloneqq\int\dd^3x\,\eta^{\mathsf{a}}\mathcal H_{\mathsf{a}}$
	satisfy the closed Poisson-bracket algebra
	\begin{equation}
		\begin{aligned}
			\big[\mathcal H[\eta],\mathcal H[\zeta]\big]
			&=\mathcal H[[\eta,\zeta]],\\
			\big[\mathcal H[\eta],\widehat{\mathcal H}[u]\big]
			&=\widehat{\mathcal H}[\eta^{\mathsf{a}}\partial_{\mathsf{a}} u]
			+\mathcal H[uA\partial_z\eta],\\
			\big[\widehat{\mathcal H}[u],\widehat{\mathcal H}[w]\big]
			&=\widehat{\mathcal H}[A(w\partial_z u-u\partial_z w)]
			+\mathcal H[h^{\mathsf{a} i}(u\partial_i w-w\partial_i u)].
		\end{aligned}
		\label{eq:retainedalgebra}
	\end{equation}
	Hence $\pi_N\weak0$, $\pi_{\mathsf{a}}^{(N)}\weak0$,
	$\widehat{\mathcal H}\weak0$, and $\mathcal H_{\mathsf{a}}\weak0$ are
	all first class. They generate the residual time and tangential
	spatial diffeomorphisms, and no tertiary constraints arise.
	
	In what follows, we track the constraint classification both in the
	full 20-dimensional extended phase space
	$\{N,\pi_N;\,N^{\mathsf{a}},\pi_{\mathsf{a}}^{(N)};\,A,p_A;\,h_{ij},\pi^{ij}\}$
	and, equivalently, in the 14-dimensional reduced phase space
	$\{A,p_A;\,h_{ij},\pi^{ij}\}$ obtained by treating $N$ and
	$N^{\mathsf{a}}$ as Lagrange multipliers (omitting their three
	conjugate pairs together with the primary
	constraints~\eqref{eq:primaryN}). Both viewpoints yield identical DOF counts via the formula
	\begin{equation}
		\#_{\rm dof}=\frac{1}{2}\big(2\#_{\rm var}-2\#_{\rm 1st}-\#_{\rm 2nd}\big).
		\label{eq:diracFormula}
	\end{equation}
	
	\subsection{A nondegenerate four-degree-of-freedom example}
	
	As a concrete illustration, we start from the constant-coefficient
	combination $B(\mathcal O_1+\mathcal O_2-\mathcal O_3)$, which
	reduces to the Einstein--Hilbert Lagrangian up to a total divergence
	via Eq.~\eqref{eq:boundaryB}, and add the two scalar-Hessian
	operators $\mathcal O_3$ and $\mathcal O_4$:
	\begin{equation}
		(d_1,d_2,d_3,d_4)=(B,\,B,\,-B+\alpha,\,\beta),
		\label{eq:ndcoeff}
	\end{equation}
	where $B$, $\alpha$, and $\beta$ are constants. The resulting
	covariant Lagrangian and its directly gauge-fixed spatial-gauge
	counterpart take the forms
	\begin{align}
		\mathcal{L}_{\ND}&\simeq B R+\frac{\alpha T^2}{2X}
		+\frac{\beta P^{ab}W_a W_b}{4X^2},\label{eq:ndcov}\\
		\mathcal{L}_{\ND,\sg}&\simeq B(\R+K_{ij}K^{ij}-K^2)
		-\frac{\beta Q^2}{s^2}
		-\frac{\alpha}{s}(\tau+b)^2
		+\frac{\beta}{s^2}\overline w_i\overline w^i .\label{eq:ndsg}
	\end{align}
	
	To carry out the retained-$A$ Hamiltonian analysis, we keep $A\ne0$
	and denote $Y\coloneqq s-A^2=-2X>0$ and
	$D_K\coloneqq K_{ij}K^{ij}-K^2$. Substituting the general ADM
	decomposition~\eqref{eq:generalHessian} into Eq.~\eqref{eq:ndcov} and
	dropping the Einstein--Hilbert boundary term yields the retained-$A$
	Lagrangian (see Appendix~\ref{app:legendre})
	\begin{equation}
		\mathcal{L}_{0,\ND}=B(\R+D_K)-\frac{\alpha}{Y} T^2
		+\frac{\beta}{Y^2}P^{ab}W_a W_b ,
		\label{eq:fullND}
	\end{equation}
	where $T$ and $P^{ab}W_a W_b$ depend on the velocity
	$v=\pounds_n A-b$ through $\varPhi_{\bm n\bm n}=v$. Evaluating
	Eq.~\eqref{eq:fullND} on a slice with $A=\D_i A=0$ while keeping $v$
	independent gives
	\begin{equation}
		\mathcal{L}_{0,\ND}\big|_{A=0}
		=B(\R+D_K)-\frac{\alpha}{s}(\tau-v)^2
		+\frac{\beta}{s^2}(\overline w_i\overline w^i-Q^2),
	\end{equation}
	from which the seven dynamical momenta read
	\begin{align}
		\frac{\pi^{ij}}{q}&=B(K^{ij}-Kh^{ij})
		-\frac{\beta Q}{s^2}p^i p^j,\\
		p_A&=\frac{2\alpha q}{s}(\tau-v).
	\end{align}
	In an orthonormal spatial frame aligned with
	$p_i=\sqrt s\,\delta_{iz}$, the $7\times7$ kinetic Hessian of
	$\mathcal{L}_{0,\ND}$ with respect to
	$(v,K_{11},K_{22},K_{33},K_{12},K_{13},K_{23})$ has determinant
	\begin{equation}
		\det\frac{\partial^2\mathcal{L}_{0,\ND}}{\partial(v,K)\partial(v,K)}
		=\frac{1024B^5\alpha(2B-\beta)}{s}.
		\label{eq:nddet}
	\end{equation}
	The Legendre transformation is therefore invertible near $A=0$
	whenever
	\begin{equation}
		s>0,\qquad N>0,\qquad B\alpha(2B-\beta)\ne0.
		\label{eq:ndregular}
	\end{equation}
	Under these nondegeneracy conditions, no extra primary constraints arise from the
	kinetic sector of $(h_{ij},A)$. Before imposing the spatial gauge, in the 20-dimensional extended phase space ($\#_{\rm var}=10$), we have
	six first-class constraints (three primary
	($\pi_N,\pi_{\mathsf{a}}^{(N)}$) and three secondary
	($\widehat{\mathcal H},\mathcal H_{\mathsf{a}}$)) and no
	second-class constraints, giving
	\begin{equation}
		\#_{\rm dof}^{\ND}=\frac{1}{2}\big(2\times10-2\times6-0\big)=4
	\end{equation}
	propagating DOFs. Equivalently, in the 14-dimensional reduced phase
	space spanned by $(h_{ij},\pi^{ij})$ and $(A,p_A)$, the three
	first-class constraints $\widehat{\mathcal H}\weak0$ and
	$\mathcal H_{\mathsf{a}}\weak0$ yield $(14-2\times3)/2=4$ DOFs.
	
	We now impose the spatial-gauge condition $A\weak0$ and perform the
	reduction without losing the momentum equation of $A$. Introducing
	$e_i\coloneqq p_i/\sqrt s$, $r\coloneqq e_i e_j\pi^{ij}$, and
	$\pi\coloneqq h_{ij}\pi^{ij}$, the inverse metric Legendre relations
	needed for $\widehat{\mathcal H}$ are
	\begin{equation}
		\begin{aligned}
			\frac{Q}{s}&=\frac{2r-\pi}{q(2B-\beta)},\\
			K&=-\frac{1}{2B}\left(\frac{\pi}{q}+\beta\frac{Q}{s}\right).
		\end{aligned}
		\label{eq:ndinverse}
	\end{equation}
	Isolating the pure-metric part of the scalar constraint through
	\begin{align}
		\mathcal T&\coloneqq\frac{1}{Bq}\left[
		\pi^{ij}\pi_{ij}-\frac{\pi^2}{2}
		+\frac{\beta(2r-\pi)^2}{2(2B-\beta)}\right],\\
		\mathcal H_b&\coloneqq\mathcal T-q\left(B\R+
		\frac{\beta\overline w_i\overline w^i}{s^2}\right),
	\end{align}
	we find that the scalar constraint~\eqref{eq:retainedconstraints}
	restricted to $A=0$ takes the form
	\begin{equation}
		\widehat{\mathcal H}\big|_{A=0}
		=\mathcal H_b+p_A\tau-\frac{s p_A^2}{4\alpha q}
		-\partial_i(p_A p^i)\weak0.
		\label{eq:ndscalar}
	\end{equation}
	In terms of the scalar variable $\rho\coloneqq p_A/q$,
	Eq.~\eqref{eq:ndscalar} becomes a first-order differential equation
	along $p^i$:
	\begin{equation}
		p^i\D_i\rho=\frac{\mathcal H_b}{q}
		-\frac{\sigma}{s}\rho-\frac{s\rho^2}{4\alpha}.
		\label{eq:rhoODE}
	\end{equation}
	Meanwhile, preserving the gauge condition $A\weak0$ in time requires
	\begin{equation}
		\dot A\big|_{A=0}
		=\big[A,\widehat{\mathcal H}[N]\big]\big|_{A=0}
		=\mathcal G_N\weak0,
		\qquad
		\mathcal G_N\coloneqq p^i\D_i N+N\left(\tau-\frac{s\rho}{2\alpha}\right).
		\label{eq:ndgaugepres}
	\end{equation}
	Because the Poisson bracket
	$[A(x),\widehat{\mathcal H}[u]]\big|_{A=0}=p^i\D_i u+u(\tau-s\rho/(2\alpha))$
	does not vanish weakly, $(A,\widehat{\mathcal H})$ form a second-class
	pair. Equation~\eqref{eq:rhoODE} determines $p_A$, while its consistency
	condition~\eqref{eq:ndgaugepres} fixes the lapse $N$.
	
	In the adapted coordinate $z=\phi$, the directional derivative
	$p^i\D_i=s\partial_z+h^{\mathsf{a} z}\partial_{\mathsf{a}}$ acts
	along the integral curves of $p^i$ defined by
	\begin{equation}
		\frac{\dd x^{\mathsf{a}}}{\dd z}=\frac{h^{\mathsf{a} z}}{s}.
		\label{eq:characteristics}
	\end{equation}
	Since $p^i\partial_i z=s>0$, any two-surface $z=z_0$ is locally
	transverse to these curves. Along each integral curve,
	Eqs.~\eqref{eq:rhoODE} and~\eqref{eq:ndgaugepres} reduce to a pair of
	coupled first-order ordinary differential equations that uniquely
	determine $\rho$ and $N$ locally once their values $\rho_0$ and
	$N_0>0$ are specified on $z=z_0$ (see Appendix~\ref{app:legendre}).
	Here $N_0>0$ reflects the residual lapse normalization freedom,
	whereas $\rho_0$ evolves in time according to the retained
	Hamilton equation for $p_A$ evaluated at $z=z_0$, given explicitly in
	Eq.~\eqref{eq:inheritedRho}. As verified in Appendix~\ref{app:noether},
	once $\rho_0$ obeys Eq.~\eqref{eq:inheritedRho}, the evolution
	equation for $p_A$ is automatically satisfied everywhere along these
	integral curves, in complete agreement with the
	residual Noether identity~\eqref{eq:missingequation}. Consequently,
	no additional constraint is induced on the metric variables.
	
	Restricting the kinetic term of the phase-space action to the
	spatial-gauge surface $A=0$,
	\begin{equation}
		\int\dd^3x\,(\pi^{ij}\dot h_{ij}+p_A\dot A)
		\quad\longrightarrow\quad
		\int\dd^3x\,\pi^{ij}\dot h_{ij},
		\label{eq:ndpullback}
	\end{equation}
	we see that $p_A$ drops out since $\dot A=0$, leaving the standard
	Poisson brackets for $(h_{ij},\pi^{ij})$. Let us verify the DOF count after imposing the spatial
	gauge from both perspectives:
	\begin{itemize}
		\item In the 20-dimensional extended phase space ($\#_{\rm var}=10$),
		imposing $A\weak0$ and its preservation condition~\eqref{eq:ndgaugepres}
		converts $\{\pi_N,\,\mathcal G_N,\,A,\,\widehat{\mathcal H}\}$ into
		four second-class constraints (with time preservation of
		$\mathcal G_N\weak0$ fixing $\lambda_N$). Meanwhile, the
		lapse-completed tangential diffeomorphism generators
		$\widetilde{\mathcal H}_{\mathsf{a}}\coloneqq\mathcal H_{\mathsf{a}}+\pi_N\partial_{\mathsf{a}} N$
		(which are weakly equivalent to $\mathcal H_{\mathsf{a}}$ and
		generate tangential diffeomorphisms on $N$ as well as on
		$(h_{ij},A)$) commute weakly with all constraints including
		$\mathcal G_N\weak0$, so the four constraints
		$\{\pi_{\mathsf{a}}^{(N)},\,\widetilde{\mathcal H}_{\mathsf{a}}\}$
		($\mathsf{a}=1,2$) remain first class. Equation~\eqref{eq:diracFormula}
		gives $\frac{1}{2}(2\times10-2\times4-4)=4$.
		\item Equivalently, after eliminating $(A,p_A)$ via $A=0$ and
		Eq.~\eqref{eq:rhoODE}, we are left with the 12-dimensional metric
		phase space $(h_{ij},\pi^{ij})$ subject only to the two tangential
		first-class constraints $\mathcal C_{\mathsf{a}}\weak0$
		($\mathsf{a}=1,2$), yielding
		\begin{equation}
			\#_{\rm dof}^{\ND}=\frac{1}{2}\big(12-2\times2\big)=4.
			\label{eq:ndcount}
		\end{equation}
	\end{itemize}
	
	It is instructive to compare this result with the timelike
	unitary-gauge description of the same covariant action for the
	representative parameter choice
	\begin{equation}
		B>0,\qquad \alpha=-B,\qquad \beta=B.
		\label{eq:example}
	\end{equation}
	In the timelike-gradient sector ($X>0$), fixing the unitary gauge
	$\phi=t$ maps Eq.~\eqref{eq:ndcov} to the SCG Lagrangian
	$B(\R+K_{ij}K^{ij}-2K^2+a_i a^i)$. Because of the $a_i a^i$ term, the
	lapse $N$ enters with spatial derivatives and yields the secondary
	lapse constraint
	\begin{equation}
		\mathcal C_{\ug}=\frac{1}{Bq}\left(\pi^{ij}\pi_{ij}-\frac{2}{5}\pi^2\right)
		-Bq\R+Bq(a_i a^i+2\D_i a^i)\weak0,
	\end{equation}
	whose variation with respect to $N$ at fixed $(h_{ij},\pi^{ij})$ is
	the elliptic differential operator
	\begin{equation}
		\delta_N\mathcal C_{\ug}
		=\frac{2Bq}{N}\D_i\left[N\D^i\left(\frac{\delta N}{N}\right)\right].
	\end{equation}
	Assuming that $\delta N$ vanishes on the boundary (or at spatial infinity),
	$\delta_N\mathcal C_{\ug}=0$ admits only the trivial solution $\delta N=0$ (see
	Appendix~\ref{app:noether}), so $(\pi_N,\mathcal C_{\ug})$ form a
	second-class pair while the three spatial diffeomorphism pairs
	$(\pi_i^{(N)},\mathcal C_i+\pi_N\partial_i N)$ remain first class. 
	In the 20-dimensional unitary-gauge phase space spanned by $\{h_{ij},N,N^i\}$ and their conjugate momenta, we have six first-class and two second-class constraints, giving $\frac{1}{2}(2\times10-2\times6-2)=3$ DOFs (or equivalently $(14-2-2\times3)/2=3$ in the 14-dimensional phase space omitting $N^i$). For the same covariant correspondence~\eqref{eq:ndcov} with parameters~\eqref{eq:example}, Eq.~\eqref{eq:nddet} remains nonvanishing in the spacelike sector and yields four DOFs instead of three.
	
	\subsection{An explicit propagating scalar excitation}\label{sec:waves}
	
	To verify directly that the fourth DOF found above corresponds to a genuinely propagating mode rather than a gauge artifact, we study linear perturbations around Minkowski spacetime
	$g_{\mu\nu}=\eta_{\mu\nu}$ with a constant spacelike scalar
	gradient $\phi=z$, which is an exact background solution of
	Eq.~\eqref{eq:ndcov}.
	
	Consider first an axially symmetric scalar perturbation in the
	spatial gauge,
	\begin{equation}
		\delta h_{xx}=\delta h_{yy}=2\zeta(t,z),\qquad
		\delta h_{zz}=2\kappa(t,z),\qquad
		N=1+n(t,z),\qquad N^i=0.
	\end{equation}
	Expanding the action to quadratic order and integrating by parts
	gives
	\begin{equation}
		\mathcal{L}^{(2)}=-2B\dot\zeta^2-4B\dot\zeta\dot\kappa-\beta\dot\kappa^2
		+2B\zeta'^2+4B\zeta' n'-\alpha(n'+2\zeta')^2,
		\label{eq:quadratic}
	\end{equation}
	where a prime denotes $\partial_z$. For modes with nonzero
	wavenumber $k_z$, varying with respect to $n$ yields
	$n'=2(B/\alpha-1)\zeta'$. As a consistency check that no equation of
	motion has been lost by setting $\delta N^z=\delta\phi=0$ in this
	ansatz, one may retain $w\coloneqq\delta N^z$ and
	$\varphi\coloneqq\delta\phi$ prior to variation. The kinetic mixing
	in Eq.~\eqref{eq:quadratic} becomes $-4B\dot\zeta(\dot\kappa-w')$,
	$-\beta\dot\kappa^2$ becomes $-\beta\dot Z_1^2$ with
	$Z_1\coloneqq\varphi'-\kappa$, and the last term becomes $-\alpha F^2$
	with $F\coloneqq-\ddot\varphi+\dot w+n'+2\zeta'$. Setting
	$w=\varphi=0$ after variation gives the longitudinal shift equation
	$2\alpha\dot F-4B\dot\zeta'=0$, which is automatically satisfied once
	the lapse equation $\alpha F=2B\zeta'$ holds at all times, while the
	linearized Noether identity $E_\varphi=\partial_t E_w+\partial_z E_\kappa$
	recovers the scalar equation.
	
	Introducing the diagonalized variable
	$\Upsilon\coloneqq\kappa+2B\zeta/\beta$ (for $\beta\ne0$) and
	substituting the lapse solution into Eq.~\eqref{eq:quadratic}, we
	obtain
	\begin{equation}
		\mathcal{L}^{(2)}_{\mathrm{red}}=
		\frac{2B(2B-\beta)}{\beta}\dot\zeta^2-\beta\dot\Upsilon^2
		+\frac{2B(2B-3\alpha)}{\alpha}\zeta'^2 .
	\end{equation}
	For the parameter choice~\eqref{eq:example}, this reduces to
	\begin{equation}
		\mathcal{L}^{(2)}_{\mathrm{red}}=B\big(2\dot\zeta^2-\dot\Upsilon^2-10\zeta'^2\big).
	\end{equation}
	The reduced Lagrangian evidently carries two independent scalar
	canonical momenta, confirming the four-DOF count of the previous
	subsection. Whereas $\zeta$ obeys the wave dispersion relation
	$\omega^2=5k_z^2$, the extra mode $\Upsilon$ has a wrong-sign kinetic
	term and no $z$-gradient term in this purely axial ansatz.
	
	To see how this extra mode propagates in the transverse $(x,y)$
	directions, we restore general dependence on $(t,x,y,z)$ and write
	$\gamma_{\mu\nu}\coloneqq\delta g_{\mu\nu}$ and
	$\overline P^{\mu\nu}=\operatorname{diag}(-1,1,1,0)$. Defining the
	$(2+1)$-dimensional wave operator
	$\Box_\perp\coloneqq-\partial_t^2+\partial_x^2+\partial_y^2$, the two
	linear gauge-invariant combinations associated with the extra
	operators in Eq.~\eqref{eq:ndcov} are
	\begin{align}
		F&\coloneqq\Box_\perp\delta\phi-
		\left[\overline P^{\mu\nu}\partial_\mu\gamma_{\nu z}
		-\frac{1}{2}\partial_z(\overline P^{\mu\nu}\gamma_{\mu\nu})\right],\\
		Z_1&\coloneqq\partial_z\delta\phi-\frac{1}{2}\gamma_{zz},
	\end{align}
	whose contribution to the quadratic covariant Lagrangian is simply
	\begin{equation}
		\mathcal{L}^{(2)}_{\mathrm{extra}}=-\alpha F^2+
		\beta\overline P^{\mu\nu}\partial_\mu Z_1\partial_\nu Z_1 .
	\end{equation}
	For any wave profile $\psi(t,x,y,z)$ obeying $\Box_\perp\psi=0$ with
	$k_z\ne0$, we can construct an explicit spatial-gauge perturbation
	with $\delta\phi=0$, $\gamma_{\mathsf{a}\mathsf{b}}=0$, and $N^z=0$:
	\begin{align}
		\gamma_{zz}&=-2\partial_z\psi,\qquad
		\gamma_{\mathsf{a} z}=-\partial_{\mathsf{a}}\psi,\nonumber\\
		n&=-\partial_z^{-1}\ddot\psi,\qquad
		N_{\mathsf{a}}=\partial_{\mathsf{a}}\partial_z^{-1}\dot\psi.
	\end{align}
	Although this metric perturbation takes the form of a linearized
	coordinate transformation of Minkowski space (so its linearized
	Einstein tensor vanishes identically), the full scalar-metric
	configuration has $Z_1=\partial_z\psi\ne0$ and is therefore not a
	pure diffeomorphism. 
	Moreover, a wave with nontrivial $(t,x,y)$ dependence cannot be removed by scalar field redefinitions $\phi\mapsto\tilde\phi(\phi)$, which shift $Z_1$ only by a function of $z$.
	Because $F=0$ and $\Box_\perp Z_1=0$, all linearized equations of
	motion (including the retained longitudinal shift equation) are
	satisfied. This confirms that the fourth DOF represents a genuine dynamical scalar mode propagating along the constant-$\phi$ hypersurfaces. Furthermore, for $\beta>0$ its quadratic energy
	$-\beta\int\dd^3x\,[\dot Z_1^2+|\nabla_\perp Z_1|^2]$ is negative,
	signaling a ghost instability on this nondegenerate branch.
	
	\section{Conditions for three degrees of freedom}\label{sec:three}
	
	As demonstrated in Sec.~\ref{sec:ham}, imposing the spatial gauge changes the Hamiltonian description of the theory without reducing the number of propagating degrees of freedom. Eliminating the extra
	DOF requires a genuine physical degeneracy prior to gauge
	fixing. Rather than attempting an exhaustive classification of all degenerate covariant correspondences, in this section we identify the coefficient relation that reproduces shift-symmetric quartic Horndeski theory and work out the resulting constraint structure in the spatial gauge for an explicit model.
	
	\subsection{A sufficient relation among the SCG coefficients}
	
	In Sec.~\ref{sec:ham}, the constant-coefficient combination
	$B(\mathcal O_1+\mathcal O_2-\mathcal O_3)$ reduced to the
	Einstein--Hilbert Lagrangian up to a total divergence. When the
	overall coefficient is promoted to a general function $f(X)$, the
	derivative $f_X$ enters the covariant divergence identity derived in
	Appendix~\ref{app:legendre}, and compensating this contribution uniquely
	fixes the relative coefficients of the extrinsic-curvature operators.
	Specifically, consider the coefficient relation
	\begin{equation}
		d_1=f,\qquad d_2=-d_3=f-2Xf_X,\qquad d_4=0.
		\label{eq:horcoeffgeneral}
	\end{equation}
	Notice that this is precisely the coefficient relation obtained when
	recovering quartic Horndeski theory from quadratic SCG operators via
	the covariant $3+1$ correspondence~\cite{Hu:2021bbo}. By virtue of
	the covariant identity~\eqref{eq:boundaryHor}, the covariant
	action~\eqref{eq:covaction} with the
	coefficients~\eqref{eq:horcoeffgeneral} reduces, up to a total divergence, to the shift-symmetric quartic
	Horndeski Lagrangian~\cite{Horndeski:1974wa,Deffayet:2011gz,Kobayashi:2011nu}
	with $G_4(X)=f(X)$:
	\begin{equation}
		\mathcal{L}_{\HH}\simeq f R+f_X\big[(\Box\phi)^2-
		\varPhi_{ab}\varPhi^{ab}\big].
		\label{eq:horcov}
	\end{equation}
	Equation~\eqref{eq:horcoeffgeneral} thus provides a sufficient
	condition within our four-operator correspondence to eliminate the
	Ostrogradsky degree of freedom for arbitrary $f(X)$.
	
	To trace explicitly how this elimination works in the spatial gauge, we specialize to the linear model
	\begin{equation}
		f=B+\gamma X,\qquad
		(d_1,d_2,d_3,d_4)=(B+\gamma X,\,B-\gamma X,\,-B+\gamma X,\,0),
		\label{eq:horlinear}
	\end{equation}
	where $B$ and $\gamma$ are constants. On the spatial-gauge surface
	$A=0$, we define $E\coloneqq B+\frac{1}{2}\gamma s$, while
	$f=B-\frac{1}{2}\gamma s$. After integrating by parts (see
	Appendix~\ref{app:legendre}), all spatial derivatives of the lapse drop
	out of the spatial-gauge Lagrangian, leaving~\cite{Gao:2018izs}
	\begin{align}
		\mathcal{L}_{\HH,\sg}&\simeq \mathcal{L}_{K,\HH}+U_\HH,\label{eq:horsg}\\
		\mathcal{L}_{K,\HH}&=f(K_{ij}K^{ij}-K^2)
		+2\gamma\big[(K_{ij}p^j)(K^{ik}p_k)-KQ\big],\label{eq:horK}\\
		U_\HH&=f\R+2\gamma\R_{ij}p^i p^j
		-\gamma(H_\phi^2-H_{ij}H^{ij}).\label{eq:horU}
	\end{align}
	It is worth noting that the weaker condition $d_2+d_3=0$ alone
	already cancels the explicit $b^2$ term in Eq.~\eqref{eq:generalSG},
	yet that cancellation does not by itself produce a physical
	constraint removing the fourth mode. To reveal the true degeneracy
	mechanism, we must examine the retained-$A$ Lagrangian prior to
	imposing $A=0$.
	
	\subsection{The constraint mechanism in the spatial gauge}
	
	For the linear model~\eqref{eq:horlinear}, keeping $A\ne0$ prior to gauge fixing yields the retained-$A$ Lagrangian (see Appendix~\ref{app:legendre})
	\begin{align}
		\mathcal{L}_{0,\HH}={}&(B+\gamma X)\R+2\gamma\R_{ij}p^i p^j
		-\gamma(H_\phi^2-H_{ij}H^{ij})\nonumber\\
		&+cD_K+2\gamma\big[(Kp)_i(Kp)^i-KQ\big]
		+2\gamma A(K_{ij}H^{ij}-KH_\phi),
		\label{eq:fullHor}
	\end{align}
	where $c\coloneqq B-\frac{\gamma}{2}(A^2+s)$ and
	$e\coloneqq c+\gamma s=B-\gamma X$ (reducing to $f$ and $E$ at
	$A=0$, respectively), and $D_K\coloneqq K_{ij}K^{ij}-K^2$. 
	Unlike the nondegenerate example~\eqref{eq:fullND}, Eq.~\eqref{eq:fullHor} is completely independent of the velocity $v=\pounds_n A-b$ as well as $\D_i A$ and $a_i$. In the
	20-dimensional extended phase space spanned by
	$\{N,N^{\mathsf{a}},A,h_{ij}\}$ and their conjugate momenta
	$\{\pi_N,\pi_{\mathsf{a}}^{(N)},p_A,\pi^{ij}\}$, we therefore obtain
	four primary constraints. In addition to $\pi_N\weak0$ and
	$\pi_{\mathsf{a}}^{(N)}\weak0$ ($\mathsf{a}=1,2$), the momentum
	conjugate to $A$ vanishes identically,
	\begin{equation}
		p_A\weak0,
		\label{eq:horprimary}
	\end{equation}
	whose time consistency must be enforced before restricting to $A=0$.
	
	Meanwhile, the metric kinetic Hessian
	$M^{ij,kl}\coloneqq\partial^2\mathcal{L}_{0,\HH}/\partial K_{ij}\partial K_{kl}$
	has determinant $-1024c^2 e^4$ in an orthonormal frame (reducing to
	$-1024f^2 E^4$ at $A=0$), so the metric Legendre transformation is invertible
	near $A=0$ provided
	\begin{equation}
		fE\ne0.
		\label{eq:horregular1}
	\end{equation}
	On $A=0$, the metric conjugate momentum reads
	\begin{equation}
		\frac{\pi^{ij}}{q}=f(K^{ij}-Kh^{ij})+
		\gamma\big[2p^{(i}(Kp)^{j)}-Qh^{ij}-Kp^i p^j\big].
		\label{eq:hormomentum}
	\end{equation}
	Let $h_{0,\HH}\coloneqq2\pi^{ij}K_{ij}-q\mathcal{L}_{0,\HH}$ denote
	the metric Legendre transform of $q\mathcal{L}_{0,\HH}$ with
	$K_{ij}=K_{ij}(h,\pi,A)$, and define the retained-$A$ scalar
	Hamiltonian density
	$\widehat{\mathcal H}_{\HH}\coloneqq h_{0,\HH}-A\mathcal C_z$ (any
	terms proportional to $p_A$ can be absorbed into the Lagrange
	multiplier of the primary constraint~\eqref{eq:horprimary}). The
	canonical and total Hamiltonians then take the form
	\begin{equation}
		H_{\rm T}=H_{\rm c}+\int\dd^3x\big(\lambda_N\pi_N+\lambda^{\mathsf{a}}\pi_{\mathsf{a}}^{(N)}+\lambda p_A\big),
		\qquad
		H_{\rm c}\coloneqq\int\dd^3x\big(N\widehat{\mathcal H}_{\HH}+N^{\mathsf{a}}\mathcal H_{\mathsf{a}}\big),
		\label{eq:horTotal}
	\end{equation}
	where $\mathcal H_{\mathsf{a}}=\mathcal C_{\mathsf{a}}+p_A\partial_{\mathsf{a}} A$
	as in Eq.~\eqref{eq:retainedconstraints}.
	
	Requiring time preservation of the primary constraints $\pi_N\weak0$
	and $\pi_{\mathsf{a}}^{(N)}\weak0$ generates the three residual
	diffeomorphism constraints $\widehat{\mathcal H}_{\HH}\weak0$ and
	$\mathcal H_{\mathsf{a}}\weak0$. For the additional primary
	constraint~\eqref{eq:horprimary}, defining
	\begin{equation}
		\chi\coloneqq-\frac{\partial\widehat{\mathcal H}_{\HH}}{\partial A}
		=\mathcal C_z+q\left.\frac{\partial\mathcal{L}_{0,\HH}}{\partial A}
		\right|_{K(h,\pi,A)},
		\label{eq:horExactChi}
	\end{equation}
	we obtain the Hamilton equation
	$\dot p_A=N\chi+\partial_{\mathsf{a}}(N^{\mathsf{a}} p_A)$. Since
	$N\ne0$, preserving $p_A\weak0$ in time generates a fourth secondary
	constraint:
	\begin{equation}
		\dot p_A\weak N\chi\weak0
		\quad\Longrightarrow\quad
		\chi\weak0.
		\label{eq:horPrimaryConsistency}
	\end{equation}
	
	To analyze the constraint algebra around $A=0$, it is
	convenient to introduce the metric phase-space quantities evaluated
	at $A=0$:
	\begin{align}
		S^{ij}&\coloneqq H_\phi h^{ij}-H^{ij},\\
		J&\coloneqq-2\gamma q K_{ij}S^{ij},\\
		\mathcal C_\phi&\coloneqq\mathcal C_z+J,\\
		\mathscr D&\coloneqq\gamma(\R-K_{ij}K^{ij}+K^2)
		-4\gamma^2 S^{ij}(M^{-1})_{ij,kl}S^{kl} ,
		\label{eq:Ddefinition}
	\end{align}
	where $K_{ij}=K_{ij}(h,\pi)$ is the inverse of
	Eq.~\eqref{eq:hormomentum} on $A=0$ and $M^{-1}$ is the
	symmetric-tensor inverse of $M^{ij,kl}$ evaluated at $A=0$. Denoting
	the spatial-gauge scalar constraint density by
	\begin{equation}
		\mathcal C\coloneqq2\pi^{ij}K_{ij}
		-q(\mathcal{L}_{K,\HH}+U_\HH),
	\end{equation}
	and expanding $\widehat{\mathcal H}_{\HH}$ around $A=0$ at fixed
	$(h_{ij},\pi^{ij})$ (see Appendix~\ref{app:legendre}), we find
	\begin{equation}
		\widehat{\mathcal H}_{\HH}(A)
		=\mathcal C-A\mathcal C_\phi-\frac{q}{2}\mathscr D A^2+O(A^3).
		\label{eq:horHexpansion}
	\end{equation}
	Accordingly, Eq.~\eqref{eq:horExactChi} expands as
	$\chi=\mathcal C_\phi+q\mathscr D A+O(A^2)$, and its Poisson bracket
	with $p_A$ at $A=0$ evaluates directly to
	\begin{equation}
		[p_A(x),\chi(y)]\big|_{A=0}=-q\mathscr D\,\delta^3(x-y).
		\label{eq:horsecondclass}
	\end{equation}
	Under the nondegeneracy condition
	\begin{equation}
		\mathscr D\ne0,
		\label{eq:horregular2}
	\end{equation}
	this bracket is nonvanishing and invertible near $A=0$.
	Denoting the physical second-class pair by
	$(\theta_1,\theta_2)\coloneqq(p_A,\chi)$, with
	$\mu_A\coloneqq\partial_A\chi$ (so that $\mu_A|_{A=0}=q\mathscr D$)
	and $\mathcal K_A\coloneqq[\chi,\chi]$, its $2\times2$
	Poisson-bracket matrix
	$\varDelta_{IJ}(x,y)\coloneqq[\theta_I(x),\theta_J(y)]$ and local
	inverse take the block form
	\begin{equation}
		\varDelta=\begin{pmatrix}0&-\mu_A\\\mu_A&\mathcal K_A\end{pmatrix},
		\qquad
		\varDelta^{-1}=\begin{pmatrix}
			\mu_A^{-1}\mathcal K_A\mu_A^{-1}&\mu_A^{-1}\\-\mu_A^{-1}&0
		\end{pmatrix}.
		\label{eq:horphysicalinverse}
	\end{equation}
	Notice that Eq.~\eqref{eq:horphysicalinverse} requires no inverse of
	the self-bracket $\mathcal K_A$ and is nonsingular locally whenever
	Eq.~\eqref{eq:horregular2} holds. Preserving the secondary
	constraint $\chi\weak0$ in time gives
	\begin{equation}
		\dot\chi(x)=[\chi(x),H_{\rm c}]
		+\int\dd^3y\,\lambda(y)[\chi(x),p_A(y)]\weak0,
		\label{eq:horSecondaryConsistency}
	\end{equation}
	which algebraically determines the Lagrange multiplier $\lambda$
	(with coefficient $q\mathscr D$ at $A=0$) and yields no tertiary
	constraint. Meanwhile, the residual diffeomorphism constraints
	remain first class with respect to the Dirac bracket of $(p_A,\chi)$
	(equivalently, their first-class extensions
	$\widehat{\mathcal H}_{\HH}^*$ and $\mathcal H_{\mathsf{a}}^*$ in
	Eq.~\eqref{eq:horFirstClassExtension} commute weakly with all
	constraints). Prior to imposing the spatial gauge, the 20-dimensional
	extended phase space ($\#_{\rm var}=10$) therefore carries six
	first-class constraints
	($\pi_N,\pi_{\mathsf{a}}^{(N)},\widehat{\mathcal H}_{\HH}^*,\mathcal H_{\mathsf{a}}^*$)
	and two second-class constraints ($p_A,\chi$), yielding
	$\frac{1}{2}(2\times10-2\times6-2)=3$ DOFs. Equivalently, in the
	14-dimensional reduced phase space omitting $(N,N^{\mathsf{a}})$,
	three first-class and two second-class constraints yield
	$(14-2\times3-2)/2=3$ DOFs.
	
	We now pass to the spatial gauge. First, assuming $fE\ne0$ and
	$\mathscr D\ne0$, we eliminate the physical second-class pair
	$(p_A,\chi)$ strongly. Solving $\chi=0$ locally for
	$A=A_{\rm sol}(h,\pi)$ near $A=0$ gives the effective scalar
	Hamiltonian density
	$\mathcal H_{\rm eff}\coloneqq\widehat{\mathcal H}_{\HH}(A_{\rm sol})$:
	\begin{equation}
		A_{\rm sol}=-\frac{\mathcal C_\phi}{q\mathscr D}
		+O(\mathcal C_\phi^2),
		\qquad
		\mathcal H_{\rm eff}=\mathcal C+
		\frac{\mathcal C_\phi^2}{2q\mathscr D}
		+O(\mathcal C_\phi^3).
		\label{eq:horelimination}
	\end{equation}
	Since $p_A=0$ holds strongly on this reduced surface, the
	Poisson brackets among $(h_{ij},\pi^{ij})$ remain unchanged, and we are
	left with the 12-dimensional metric phase space subject to the three
	first-class constraints $\mathcal H_{\rm eff}\weak0$ and
	$\mathcal C_{\mathsf{a}}\weak0$ ($\mathsf{a}=1,2$). Imposing the
	spatial gauge $A_{\rm sol}\weak0$ is then locally equivalent to
	imposing $\mathcal C_\phi\weak0$. On this gauge surface,
	$\mathcal H_{\rm eff}$ coincides with $\mathcal C$, and the complete
	set of constraints on the metric phase space becomes
	\begin{equation}
		\mathcal C\weak0,\qquad \mathcal C_\phi\weak0,
		\qquad \mathcal C_{\mathsf{a}}\weak0\quad(\mathsf{a}=1,2).
		\label{eq:horGaugeConstraints}
	\end{equation}
	Thus, $\mathcal C_\phi\weak0$ simply represents the spatial-gauge condition expressed on the metric
	phase space after $(A,p_A)$ has been eliminated by the original
	physical second-class pair $(p_A,\chi)$.
	
	Finally, we examine the constraint algebra and time consistency on
	the 12-dimensional metric phase space. Because
	$\mathcal H_{\rm eff}-\mathcal C=O(\mathcal C_\phi^2)$, their
	functional derivatives and the resulting Poisson
	brackets coincide on $\mathcal C_\phi=0$. As shown in
	Appendix~\ref{app:brackets} for an arbitrary spatial metric $h_{ij}$,
	the scalar constraint self-bracket evaluates to
	\begin{equation}
		\big[\mathcal C[u],\mathcal C[v]\big]
		=\int\dd^3x\,(u\D_i v-v\D_i u)
		\big(h^{ij}\mathcal C_j+p^i J\big),
		\label{eq:CC}
	\end{equation}
	where $\mathcal C[u]\coloneqq\int\dd^3x\,u\mathcal C$. With
	$p_i=\delta_i^z$, the vector on the right-hand side equals
	$h^{i\mathsf{a}}\mathcal C_{\mathsf{a}}+p^i\mathcal C_\phi$, so
	Eq.~\eqref{eq:CC} vanishes weakly on the constraint
	surface~\eqref{eq:horGaugeConstraints} and $\mathcal C\weak0$ is
	automatically preserved in time. For the mixed bracket between
	$\mathcal C_\phi$ and $\mathcal C[N]$, all second derivatives of $N$
	cancel identically (Appendix~\ref{app:brackets}), leaving
	\begin{equation}
		\mathcal E[N]\coloneqq\big[\mathcal C_\phi,\mathcal C[N]\big]
		=N\mathcal F+\mathcal C\partial_z N-q\mathscr D\,p^i\D_i N,
		\qquad \mathcal F\coloneqq\big[\mathcal C_\phi,\mathcal C[1]\big],
		\label{eq:mixedbracket}
	\end{equation}
	where $\mathcal F$ is a local density independent of $N$. Under
	tangential spatial diffeomorphisms, $\mathcal C$ and $J$ transform
	as scalar densities while $\mathcal C_i$ transforms as a covector
	density, so
	\begin{equation}
		\left[\mathcal C_\phi,\int\dd^3y\,\eta^{\mathsf{a}}\mathcal C_{\mathsf{a}}\right]
		=\partial_{\mathsf{a}}(\eta^{\mathsf{a}}\mathcal C_\phi)
		+\mathcal C_{\mathsf{a}}\partial_z\eta^{\mathsf{a}}
		\weak0.
		\label{eq:horTangentialConsistency}
	\end{equation}
	The tangential shift therefore preserves $\mathcal C_\phi\weak0$ on
	the constraint surface~\eqref{eq:horGaugeConstraints}, and time
	preservation of $\mathcal C_\phi\weak0$ reduces to
	\begin{equation}
		\dot{\mathcal C}_\phi\weak\mathcal E[N]
		\weak N\mathcal F-q\mathscr D\,p^i\D_i N\weak0,
		\label{eq:horGaugeConsistency}
	\end{equation}
	or equivalently
	\begin{equation}
		q\mathscr D\,p^i\D_i N=N\mathcal F .
		\label{eq:horlapse}
	\end{equation}	
	For $\mathscr D\ne0$, Eq.~\eqref{eq:horlapse} is a first-order differential equation that locally determines the lapse $N$ along the integral curves~\eqref{eq:characteristics} once a positive lapse is specified on a transverse two-surface, generating no further metric constraint.
	
	\begin{table}[t]
		\centering
		\begin{tabular}{c|ccc}
			\hline\hline
			$[\cdot,\cdot]$ & $\mathcal C_{\mathsf{b}}(y)$ & $\mathcal C(y)$ & $\mathcal C_\phi(y)$ \\
			\hline
			$\mathcal C_{\mathsf{a}}(x)$ & $0$ & $0$ & $0$ \\
			$\mathcal C(x)$ & $0$ & $0$ & $[\mathcal C(x),\mathcal C_\phi(y)]$ \\
			$\mathcal C_\phi(x)$ & $0$ & $[\mathcal C_\phi(x),\mathcal C(y)]$ & $[\mathcal C_\phi(x),\mathcal C_\phi(y)]$ \\
			\hline\hline
		\end{tabular}
		\caption{Poisson-bracket structure of the constraints on the 12-dimensional metric phase space in the linear Horndeski model after imposing the spatial gauge $\mathcal C_\phi\weak0$, where ``$0$'' denotes entries that vanish weakly on the constraint surface~\eqref{eq:horGaugeConstraints}.}
		\label{tab:horBrackets}
	\end{table}
	
	The resulting Poisson-bracket structure on the 12-dimensional metric
	phase space is summarized in Table~\ref{tab:horBrackets}. Together
	with Eq.~\eqref{eq:CC} and the nonvanishing
	bracket~\eqref{eq:mixedbracket} (see Appendix~\ref{app:brackets} for the
	associated operator structure), it follows that
	$(\mathcal C,\mathcal C_\phi)$ form a second-class pair while the
	two tangential momentum constraints $\mathcal C_{\mathsf{a}}\weak0$
	remain first class. In the 12-dimensional metric phase space, the
	number of propagating DOFs is therefore
	\begin{equation}
		\#_{\rm dof}^{\HH}=\frac{1}{2}\big(12-2-2\times2\big)=3.
		\label{eq:horcount}
	\end{equation}
	Equivalently, in the full 20-dimensional extended phase space
	($\#_{\rm var}=10$), imposing $A\weak0$ fixes the multiplier
	$\lambda=0$ through $\dot A=[A,H_{\rm T}]\weak\lambda\weak0$.
	Substituting $A=0$ and $\lambda=0$ into
	Eq.~\eqref{eq:horSecondaryConsistency} then turns the preservation
	of $\chi\weak0$ into the lapse condition $\mathcal E[N]\weak0$
	[Eq.~\eqref{eq:horGaugeConsistency}], whose own time preservation
	determines $\lambda_N$. With the lapse-completed tangential
	generators
	$\widetilde{\mathcal H}_{\mathsf{a}}^*\coloneqq\mathcal H_{\mathsf{a}}^*+\pi_N\partial_{\mathsf{a}} N$
	commuting weakly with $\mathcal E[N]\weak0$ as well as all other
	constraints, we have four first-class constraints
	$\{\pi_{\mathsf{a}}^{(N)},\widetilde{\mathcal H}_{\mathsf{a}}^*\}$
	($\mathsf{a}=1,2$) and six second-class constraints
	$\{p_A,A,\chi,\widehat{\mathcal H}_{\HH},\pi_N,\mathcal E[N]\}$,
	again giving $\frac{1}{2}(2\times10-2\times4-6)=3$, in complete
	agreement with the three propagating DOFs of quartic Horndeski
	theory.
	
	To confirm that the nondegeneracy conditions $fE\ne0$ and
	$\mathscr D\ne0$ can be satisfied simultaneously with the constraints, consider
	initial data with $h_{ij}=\delta_{ij}$, $\phi=z$, and
	extrinsic curvature
	\begin{equation}
		K_{ij}=\operatorname{diag}(k,k,\ell),
		\qquad
		\ell=-\frac{fk}{2E},
		\label{eq:hordata}
	\end{equation}
	with $k\ne0$. For these data, $H_{ij}=\R_{ij}=0$ and all constraints
	$\mathcal C_{\mathsf{a}}=\mathcal C_\phi=\mathcal C=0$ are satisfied,
	while
	\begin{equation}
		\mathscr D=\frac{2\gamma^2 k^2}{E}\ne0
		\qquad(\gamma\ne0,\ fE\ne0).
	\end{equation}
	Static flat data with $K_{ij}=0$ give $\mathscr D=0$ and thus correspond to a degenerate case.

	\subsection{Comparison of the two spatial-gauge reductions}
	
	Table~\ref{tab:constraintCounts} summarizes the constraint classification and DOF counts before and after imposing the spatial gauge for both the nondegenerate family of Sec.~\ref{sec:ham} and the linear Horndeski model analyzed above, displaying both the 14/12-dimensional reduced phase space and the full 20-dimensional extended phase space side by side. In both cases, preserving the
	spatial gauge produces a first-order differential equation that fixes
	the lapse along the scalar-gradient direction. The crucial physical
	difference lies in which conjugate pair is eliminated by the gauge
	condition. In the nondegenerate theory, $(A,p_A)$ is a genuine
	dynamical pair, so the spatial-gauge condition $A\weak0$ together
	with the scalar constraint $\widehat{\mathcal H}\weak0$ is spent on
	eliminating $(A,p_A)$, leaving all 12 metric phase-space variables
	subject only to the two tangential first-class constraints
	$\mathcal C_{\mathsf{a}}\weak0$ (4 DOFs). In the Horndeski branch,
	by contrast, $(A,p_A)$ is already eliminated prior to gauge fixing by
	the physical second-class pair $(p_A,\chi)$. Imposing the spatial
	gauge then acts on the remaining 12-dimensional metric phase space
	through $\mathcal C_\phi\weak0$, which combines with $\mathcal C\weak 0$ to remove one additional conjugate pair (3 DOFs).
	
	\begin{table}[t]
		\centering
		\small
		\setlength{\tabcolsep}{3.5pt}
		\begin{tabular}{l|ccc|ccc|c}
			\hline\hline
			& \multicolumn{3}{c|}{Reduced phase space}
			& \multicolumn{3}{c|}{Extended phase space (20D)} & \\
			\cline{2-7}
			Theory and stage & Dim. & First class & Second class
			& $\#_{\rm 1st}$ & $\#_{\rm 2nd}$ & Constraints (1st / 2nd) & DOF \\
			\hline
			Nondegenerate (before) & 14 & $\widehat{\mathcal H},\mathcal H_{\mathsf{a}}$ & none
			& 6 & 0 & $\pi_N,\pi_{\mathsf{a}}^{(N)},\widehat{\mathcal H},\mathcal H_{\mathsf{a}}$ / none & 4 \\
			Nondegenerate (after)  & 12 & $\mathcal C_{\mathsf{a}}$ & none
			& 4 & 4 & $\pi_{\mathsf{a}}^{(N)},\widetilde{\mathcal H}_{\mathsf{a}}$ / $\pi_N,\mathcal G_N,A,\widehat{\mathcal H}$ & 4 \\
			Horndeski (before) & 14 & $\widehat{\mathcal H}_{\HH}^{*},\mathcal H_{\mathsf{a}}^{*}$ & $p_A,\chi$
			& 6 & 2 & $\pi_N,\pi_{\mathsf{a}}^{(N)},\widehat{\mathcal H}_{\HH}^{*},\mathcal H_{\mathsf{a}}^{*}$ / $p_A,\chi$ & 3 \\
			Horndeski (after) & 12 & $\mathcal C_{\mathsf{a}}$ & $\mathcal C,\mathcal C_\phi$
			& 4 & 6 & $\pi_{\mathsf{a}}^{(N)},\widetilde{\mathcal H}_{\mathsf{a}}^{*}$ / $p_A,A,\chi,\widehat{\mathcal H}_{\HH},\pi_N,\mathcal E[N]$ & 3 \\
			\hline\hline
		\end{tabular}
		\caption{Constraint classification and propagating degrees of freedom
			(DOF) before and after imposing the spatial gauge ($\mathsf{a}=1,2$).
			The left block shows the reduced phase space (omitting
			$N,N^{\mathsf{a}}$ and, after gauge fixing, eliminating $(A,p_A)$),
			while the right block lists the equivalent count in the full
			20-dimensional extended phase space ($\#_{\rm var}=10$). Here
			$\widetilde{\mathcal H}_{\mathsf{a}}\coloneqq\mathcal H_{\mathsf{a}}+\pi_N\partial_{\mathsf{a}} N$
			(and $\widetilde{\mathcal H}_{\mathsf{a}}^*\coloneqq\mathcal H_{\mathsf{a}}^*+\pi_N\partial_{\mathsf{a}} N$)
			denotes the lapse-completed tangential diffeomorphism generator,
			$\mathcal G_N$ and $\mathcal E[N]$ denote the lapse-fixing
			constraints~\eqref{eq:ndgaugepres} and~\eqref{eq:horGaugeConsistency},
			and a superscript $*$ denotes the first-class extension with respect
			to $(p_A,\chi)$.}
		\label{tab:constraintCounts}
	\end{table}

	\section{Conclusion}\label{sec:conclusion}
	
	In this paper, we have investigated the spacelike-gradient sector
	($X<0$) of the covariant correspondence~\eqref{eq:covaction} of the
	quadratic SCG Lagrangian~\eqref{eq:scg} by performing a
	Dirac--Bergmann Hamiltonian analysis in the spatial gauge
	$\pounds_n\phi=0$. Since the constant-$\phi$ hypersurfaces are
	timelike when $X<0$, they cannot coincide with the spacelike ADM
	slices. Comparing the unitary gauge ($X>0$) with the spatial gauge
	($X<0$) therefore probes two distinct causal-gradient sectors of the
	same covariant theory rather than two coordinate choices for a single
	field configuration.
	
	In Sec.~\ref{sec:corr}, we derived the geometrical correspondence between
	the constant-$\phi$ hypersurfaces and the ADM slices and obtained the
	quadratic spatial-gauge Lagrangian~\eqref{eq:generalSG}. We showed
	that even though $\pounds_n\phi=0$ in the spatial gauge, the mixed
	extrinsic curvature $\overset{u}{K}_{\bm n i}$ and normal acceleration
	$\overset{u}{a}_{\bm n}$ associated with the scalar normal $u^a$ still
	induce nontrivial metric kinetic terms in the ADM Lagrangian, while
	spatial gradients of the lapse enter through $a_i$ and $b=a_i p^i$.
	
	A central subtlety of the spatial gauge, analyzed in
	Sec.~\ref{sec:ham}, is that once a spatial coordinate is adapted to
	the scalar field ($z=\phi$), the condition $A=\pounds_n\phi=0$ fixes
	the longitudinal shift $N^z=0$. Imposing this condition directly in
	the action can discard an independent equation of motion, as reflected
	in the residual Noether identity~\eqref{eq:missingequation}. 
	By retaining $A$ as a configuration variable until the complete constraint structure is identified, we clearly separated gauge-fixing constraints from physical degeneracies across two representative branches.
	
	For the nondegenerate family~\eqref{eq:ndcoeff}, the retained-$A$
	kinetic Hessian is invertible under the nondegeneracy
	conditions~\eqref{eq:ndregular} and no extra primary constraint arises. On
	the spatial-gauge surface $A\weak0$, the scalar constraint and gauge
	preservation reduce to the coupled first-order differential
	equations~\eqref{eq:rhoODE} and~\eqref{eq:ndgaugepres} for
	$\rho\coloneqq p_A/q$ and $N$ along the integral curves of $p^i$.
	Provided that the boundary values of $\rho$ on a transverse two-surface evolve according to Eq.~\eqref{eq:inheritedRho}, the evolution equation for $p_A$ holds automatically everywhere along these integral curves, yielding four propagating DOFs both before and after gauge fixing. For the
	parameter choice~\eqref{eq:example}, this contrasts directly with the
	three DOFs found in the timelike unitary-gauge description of the same
	covariant theory. Moreover, in Sec.~\ref{sec:waves}, we constructed an
	explicit propagating scalar wave along the constant-$\phi$
	hypersurfaces in the nonzero-$k_z$ sector around Minkowski spacetime
	with $\phi=z$, confirming that the fourth DOF is a genuine
	dynamical excitation (carrying negative quadratic energy for
	$\beta>0$).
	
	In Sec.~\ref{sec:three}, imposing the Horndeski coefficient
	relation~\eqref{eq:horcoeffgeneral} recovers shift-symmetric quartic
	Horndeski theory up to a covariant boundary term. For the linear model~\eqref{eq:horlinear} ($f=B+\gamma X$), the retained-$A$ Lagrangian is independent of $\pounds_n A$, generating a physical second-class pair $(p_A,\chi)$ when $fE\ne0$ and $\mathscr D\ne0$. Eliminating $(A,p_A)$ prior to gauge fixing
	expresses the spatial-gauge condition as $\mathcal C_\phi\weak0$ on
	the 12-dimensional metric phase space, where it pairs with the
	scalar constraint $\mathcal C\weak0$ (Table~\ref{tab:horBrackets})
	and fixes the lapse via the first-order differential
	equation~\eqref{eq:horlapse}. The theory thus retains three
	propagating DOFs regardless of whether the spatial gauge is imposed. As
	summarized in Table~\ref{tab:constraintCounts}, the key distinction
	between the two branches is that the spatial gauge eliminates
	$(A,p_A)$ in the nondegenerate case, whereas in the Horndeski branch
	it acts directly on the metric phase space via
	$\mathcal C_\phi\weak0$. In particular, the cancellation of $b^2$ in
	the directly gauge-fixed Lagrangian does not by itself guarantee
	three DOFs.
	
	Several questions merit further investigation. A natural next step
	is to extend the present spatial-gauge Hamiltonian analysis to
	general nonlinear $f(X)$, higher-order SCG operators such as cubic
	monomials, and general quadratic or cubic DHOST theories, in order
	to determine whether U-DHOST models generically acquire a
	propagating fourth mode in the spacelike-gradient sector rather than
	the instantaneous modes found in the timelike
	sector~\cite{DeFelice:2018ewo,DeFelice:2021hps}. Equally worth
	exploring are global boundary conditions (including the
	lapse boundary terms on a finite region noted in
	Appendix~\ref{app:brackets}), zero modes along the scalar-gradient direction ($k_z=0$), and
	well-posedness on physically relevant backgrounds with spacelike
	scalar gradients, such as static spherically symmetric compact stars
	and hairy black hole
	spacetimes~\cite{Babichev:2016jom,BenAchour:2020wiw,Babichev:2023psy,Mukohyama:2025jzk}. We leave these issues for future work.

	\begin{acknowledgments}
		This work was supported by the National Natural Science Foundation of China (NSFC) under Grants No.~12475068 (X.G.) and No.~12547120 (Y.Y.) and the Guangdong Basic and Applied Basic Research Foundation under Grant No.~2025A1515012977 (X.G.). 
	\end{acknowledgments}

	\appendix
	\renewcommand{\thesection}{\Alph{section}}
	
	\section{Covariant identities and Legendre transformations}
	\label{app:legendre}
	
	\subsection{Covariant divergence and spatial curvature identities}
	
	The projected Hessian contractions introduced in Sec.~\ref{sec:corr}
	satisfy the covariant identities
	\begin{equation}
		\begin{aligned}
			T&=\Box\phi+\frac{Z}{2X},\\
			S&=\varPhi_{ab}\varPhi^{ab}+\frac{W_a W^a}{X}
			+\frac{Z^2}{4X^2},\\
			P^{ab}W_a W_b&=W_a W^a+\frac{Z^2}{2X}.
		\end{aligned}
	\end{equation}
	Defining the vector field
	\begin{equation}
		V^a\coloneqq\frac{\phi^a\Box\phi-W^a}{X},
	\end{equation}
	and using $\nabla_a X=-W_a$ together with the curvature convention of
	Sec.~\ref{sec:intro}, we obtain
	\begin{equation}
		\nabla_a V^a=
		\frac{(\Box\phi)^2-\varPhi_{ab}\varPhi^{ab}-R_{ab}\phi^a\phi^b}{X}
		+\frac{(\Box\phi)Z-W_a W^a}{X^2}.
		\label{eq:Videntity}
	\end{equation}
	It immediately follows from Eq.~\eqref{eq:Videntity} that, for a
	constant $B$ and an arbitrary function $f(X)$,
	\begin{align}
		B(\mathcal O_1+\mathcal O_2-\mathcal O_3)
		&=BR-B\nabla_a V^a,\label{eq:boundaryB}\\
		f\mathcal O_1+(f-2Xf_X)(\mathcal O_2-\mathcal O_3)
		&=fR+f_X\big[(\Box\phi)^2-\varPhi_{ab}\varPhi^{ab}\big]
		-\nabla_a(fV^a).\label{eq:boundaryHor}
	\end{align}
	Equations~\eqref{eq:boundaryB} and~\eqref{eq:boundaryHor} establish
	the covariant equivalence of the Lagrangians studied in
	Secs.~\ref{sec:ham} and~\ref{sec:three}, respectively. In particular,
	differentiating $f(X)$ inside the total divergence of
	Eq.~\eqref{eq:boundaryHor} is what fixes the Horndeski coefficient
	relation~\eqref{eq:horcoeffgeneral}.
	
	To simplify the spatial curvature terms in the spatial-gauge
	Lagrangians, we also employ the three-dimensional Ricci identity
	\begin{equation}
		\R_{ij}p^i p^j=H_\phi^2-H_{ij}H^{ij}-\D_i F^i,
		\qquad F^i\coloneqq H_\phi p^i-H^{ij}p_j .\label{eq:spatialRicci}
	\end{equation}
	For any scalar function $g$, integration by parts gives
	$\int\dd t\,\dd^3x\,Nq\,g\D_i F^i\simeq-\int\dd t\,\dd^3x\,Nq\,F^i(\D_i g+g a_i)$.
	Combining this with $\D_i X=-H_{ij}p^j$ and $\pounds_n X=Q$ on the
	spatial-gauge surface yields the $f_X$ terms in
	Eq.~\eqref{eq:generalK} as well as the simplified spatial-gauge
	Lagrangians~\eqref{eq:ndsg} and~\eqref{eq:horsg}.
	
	\subsection{Retained-$A$ Legendre transformation: Nondegenerate family}
	
	Prior to imposing $A=0$, we denote $Y\coloneqq s-A^2=-2X>0$,
	$v\coloneqq\pounds_n A-b$, $d_i\coloneqq\D_i A$, and
	$D_K\coloneqq K_{ij}K^{ij}-K^2$. Contracting the general ADM
	components~\eqref{eq:generalHessian} of the scalar Hessian with
	$\nabla^b\phi=-A n^b+p^b$ yields
	\begin{equation}
		W_{\bm n}=-Av+p^i d_i-Q,\qquad
		W_i=H_{ij}p^j-A d_i.
	\end{equation}
	Substituting these expressions together with
	Eq.~\eqref{eq:generalHessian} into Eq.~\eqref{eq:ndcov} and dropping
	the Einstein--Hilbert boundary term gives the retained-$A$
	Lagrangian~\eqref{eq:fullND}. On an ADM slice with $A=\D_i A=0$ and
	$v$ kept independent, the Hessian with respect to $v$ is
	$-2\alpha/s$, while the $6\times6$ metric kinetic block in an
	orthonormal frame aligned with $p_i=\sqrt s\,\delta_{iz}$ has
	determinant $-512B^5(2B-\beta)$ (with each off-diagonal metric
	component counted once). Taking the product gives
	Eq.~\eqref{eq:nddet}. Solving $p_A=2\alpha q(\tau-v)/s$ for
	$v=\tau-sp_A/(2\alpha q)$ directly produces the scalar
	constraint~\eqref{eq:ndscalar}, while
	$\dot A=N(v+b)+N^i\partial_i A$ yields the gauge-preservation
	equation~\eqref{eq:ndgaugepres}.
	
	Along each integral curve~\eqref{eq:characteristics} of the
	vector field $p^i$, Eqs.~\eqref{eq:rhoODE} and~\eqref{eq:ndgaugepres}
	reduce to the coupled first-order ordinary differential equations
	\begin{equation}
		\begin{aligned}
			\frac{\dd\rho}{\dd z}&=\frac{\mathcal H_b}{qs}
			-\frac{\sigma}{s^2}\rho-\frac{\rho^2}{4\alpha},\\
			\frac{\dd\ln N}{\dd z}&=-\frac{\tau}{s}+\frac{\rho}{2\alpha}.
		\end{aligned}
		\label{eq:characteristicODE}
	\end{equation}
	For $\alpha\ne0$, specifying
	$\rho_0(x^{\mathsf{a}})$ and $N_0(x^{\mathsf{a}})>0$ on a transverse
	two-surface $z=z_0$ uniquely determines $\rho$ and $N$ locally along
	these curves.
	
	To derive the evolution equation governing $p_A$ (and in particular
	its boundary data $\rho_0$ on $z=z_0$), we vary the retained
	Lagrangian~\eqref{eq:fullND} with respect to $A$ and $\D_i A$ at
	fixed $v$ and $K_{ij}$, and then evaluate on $A=\D_i A=0$. Using
	$\rho=p_A/q=2\alpha(\tau-v)/s$, we obtain
	\begin{equation}
		\begin{aligned}
			\left.\frac{\partial\mathcal{L}_{0,\ND}}{\partial A}\right|_0
			&=\rho\left(K+\frac{Q}{s}\right)
			-\frac{2\beta Q}{s^2}\left(v+\frac{\sigma}{s}\right),\\
			\left.\frac{\partial\mathcal{L}_{0,\ND}}{\partial(\D_i A)}\right|_0
			&=\frac{2\beta Q}{s^2}p^i.
		\end{aligned}
		\label{eq:ndAderivatives}
	\end{equation}
	The Hamilton equation following from Eq.~\eqref{eq:retainedH} on
	$A=0$ is therefore
	\begin{align}
		\dot p_A={}&N\mathcal C_z+\partial_{\mathsf{a}}(N^{\mathsf{a}} p_A)
		+Nq\rho\left(K+\frac{Q}{s}\right)\nonumber\\
		&-\frac{2\beta NqQ}{s^2}\left(v+\frac{\sigma}{s}\right)
		-\partial_i\left(\frac{2\beta NqQ}{s^2}p^i\right).
		\label{eq:pdotA}
	\end{align}
	Combining Eq.~\eqref{eq:pdotA} with
	$\dot q=NqK+\partial_{\mathsf{a}}(N^{\mathsf{a}} q)$ on $A=0$ gives
	the evolution equation for $\rho=p_A/q$:
	\begin{align}
		(\partial_t-N^{\mathsf{a}}\partial_{\mathsf{a}})\rho={}&\frac{N\mathcal C_z}{q}
		+\frac{N\rho Q}{s}
		-\frac{2\beta NQ}{s^2}\left(v+\frac{\sigma}{s}\right)\nonumber\\
		&-\frac{1}{q}\partial_i\left(\frac{2\beta NqQ}{s^2}p^i\right),
		\qquad v=-p^i\D_i\ln N .
		\label{eq:inheritedRho}
	\end{align}
	
	\subsection{Retained-$A$ Legendre transformation: Linear Horndeski model}
	
	For the linear Horndeski model $f=B+\gamma X$ in Eq.~\eqref{eq:horlinear}, substituting the general ADM Hessian~\eqref{eq:generalHessian} into Eq.~\eqref{eq:horcov} and integrating by parts eliminates all explicit dependence on $v$, $\D_i A$, and $a_i$, yielding the retained-$A$ Lagrangian~\eqref{eq:fullHor}.
	In an orthonormal frame with independent symmetric components, the
	metric kinetic Hessian of $\mathcal{L}_{0,\HH}$ has determinant
	$-1024c^2 e^4$, which reduces to $-1024f^2 E^4$ at $A=0$ (in general
	spatial coordinates, the determinant acquires an overall factor
	$(\det h)^{-4}$, leaving the rank unchanged). The metric conjugate
	momentum on $A=0$ is given in Eq.~\eqref{eq:hormomentum}, and the
	inverse $M^{-1}$ appearing in Eq.~\eqref{eq:Ddefinition} satisfies
	$M^{ij,kl}(M^{-1})_{kl,mn}=\delta^{(i}_m\delta^{j)}_n$ on symmetric
	tensors at $A=0$.
	
	At fixed $(h_{ij},\pi^{ij})$, the partial derivatives of the metric
	Legendre transform $h_{0,\HH}=2\pi^{ij}K_{ij}-q\mathcal{L}_{0,\HH}$
	with respect to $A$ obey
	\begin{equation}
		\begin{aligned}
			\partial_A h_{0,\HH}&=-q\,\partial_A\mathcal{L}_{0,\HH},\\
			\partial_A^2 h_{0,\HH}&=-q\left[\mathcal{L}_{0,\HH,AA}
			-\mathcal{L}_{0,\HH,AK}M^{-1}\mathcal{L}_{0,\HH,KA}\right].
		\end{aligned}
	\end{equation}
	The first relation yields the exact secondary
	constraint~\eqref{eq:horExactChi} in Sec.~\ref{sec:three}. Evaluating the
	derivatives of Eq.~\eqref{eq:fullHor} at $A=0$ gives
	$\mathcal{L}_{0,\HH,AK_{ij}}=-2\gamma S^{ij}$ and
	$\mathcal{L}_{0,\HH,AA}=\gamma(\R-D_K)$, which directly produce the
	small-$A$ expansion~\eqref{eq:horHexpansion} and the Poisson
	bracket~\eqref{eq:horsecondclass}.
	
	\section{Residual diffeomorphisms and constraint propagation}
	\label{app:noether}
	
	\subsection{Residual Noether identities and constraint propagation}
	
	With the spatial coordinate fixed to $z=\phi$, the residual active
	diffeomorphisms $\delta g_{\mu\nu}=\pounds_\xi g_{\mu\nu}$ satisfy
	$\xi^z=0$. Writing $N^i=(N^{\mathsf{a}},-NA)$, the metric variables
	transform, in addition to Eq.~\eqref{eq:deltaA}, as
	\begin{equation}
		\begin{aligned}
			\delta h_{ij}={}&\xi^0\dot h_{ij}+\xi^{\mathsf{a}}\partial_{\mathsf{a}} h_{ij}
			+h_{\mathsf{a} j}\partial_i\xi^{\mathsf{a}}
			+h_{i\mathsf{a}}\partial_j\xi^{\mathsf{a}}
			+N_j\partial_i\xi^0+N_i\partial_j\xi^0,\\
			\delta N={}&\xi^\mu\partial_\mu N+N\dot\xi^0-NN^i\partial_i\xi^0,\\
			\delta N^{\mathsf{a}}={}&\xi^\mu\partial_\mu N^{\mathsf{a}}+\dot\xi^{\mathsf{a}}
			-N^i\partial_i\xi^{\mathsf{a}}
			+N^{\mathsf{a}}(\dot\xi^0-N^i\partial_i\xi^0)
			-N^2 h^{\mathsf{a} i}\partial_i\xi^0 .
		\end{aligned}
		\label{eq:residualtransforms}
	\end{equation}	
	Let $\widetilde{\mathcal E}_I\coloneqq\delta S/\delta\Phi^I$, with
	components
	$(\widetilde{\mathcal E}_N,\widetilde{\mathcal E}_{N^{\mathsf{a}}},\widetilde{\mathcal E}_A,\widetilde{\mathcal E}^{ij})$,
	denote the functional derivatives (tensor densities) of the retained
	action with respect to $\Phi^I=(N,N^{\mathsf{a}},A,h_{ij})$, so that
	$\delta S=\int\dd^4x\sum_I\widetilde{\mathcal E}_I\delta\Phi^I$, and
	define
	\begin{equation}
		\mathcal B^i\coloneqq-NN^i\widetilde{\mathcal E}_N
		-(N^{\mathsf{a}} N^i+N^2 h^{\mathsf{a} i})\widetilde{\mathcal E}_{N^{\mathsf{a}}}
		+Np^i\widetilde{\mathcal E}_A+2N_j\widetilde{\mathcal E}^{ij}.
	\end{equation}
	Inserting Eq.~\eqref{eq:residualtransforms} into $\delta S=0$ and
	integrating by parts to isolate the three arbitrary gauge parameters
	$(\xi^0,\xi^{\mathsf{a}})$ gives the residual Noether identities
	\begin{align}
		0={}&\sum_I\widetilde{\mathcal E}_I\dot\Phi^I
		-\partial_t(N\widetilde{\mathcal E}_N+N^{\mathsf{a}}\widetilde{\mathcal E}_{N^{\mathsf{a}}})
		-\partial_i\mathcal B^i,\label{eq:timeidentity}\\
		0={}&\widetilde{\mathcal E}_N\partial_{\mathsf{a}} N
		+\widetilde{\mathcal E}_A\partial_{\mathsf{a}} A
		+\widetilde{\mathcal E}^{ij}\partial_{\mathsf{a}} h_{ij}
		+\widetilde{\mathcal E}_{N^{\mathsf{b}}}\partial_{\mathsf{a}} N^{\mathsf{b}}
		-\partial_t\widetilde{\mathcal E}_{N^{\mathsf{a}}}\nonumber\\
		&-\partial_i\big(2h_{\mathsf{a} j}\widetilde{\mathcal E}^{ij}
		-N^i\widetilde{\mathcal E}_{N^{\mathsf{a}}}\big).
		\label{eq:tangidentity}
	\end{align}
	When $A=0$ and all field equations except $\widetilde{\mathcal E}_A=0$
	hold, Eq.~\eqref{eq:timeidentity} reduces directly to
	Eq.~\eqref{eq:missingequation}, confirming that the residual Noether
	identity determines $\widetilde{\mathcal E}_A=\delta S/\delta A$ only
	up to an arbitrary integration function constant along the integral curves of $p^i$.
	
	When the dynamical Hamilton equations for $(h_{ij},A)$ (together with
	any physical second-class constraints) are satisfied, we have
	$\widetilde{\mathcal E}_N=-\widehat{\mathcal H}$ and
	$\widetilde{\mathcal E}_{N^{\mathsf{a}}}=-\mathcal H_{\mathsf{a}}$.
	Equations~\eqref{eq:timeidentity} and~\eqref{eq:tangidentity} then
	yield the off-shell evolution equations for the residual secondary
	constraints:
	\begin{align}
		\dot{\mathcal H}_{\mathsf{a}}={}&\widehat{\mathcal H}\partial_{\mathsf{a}} N
		+\mathcal H_{\mathsf{b}}\partial_{\mathsf{a}} N^{\mathsf{b}}
		+\partial_i(N^i\mathcal H_{\mathsf{a}}),
		\label{eq:tangprop}\\
		N\dot{\widehat{\mathcal H}}+N^{\mathsf{a}}\dot{\mathcal H}_{\mathsf{a}}
		={}&\partial_i\left[NN^i\widehat{\mathcal H}
		+(N^{\mathsf{a}} N^i+N^2 h^{\mathsf{a} i})\mathcal H_{\mathsf{a}}\right].
		\label{eq:timeprop}
	\end{align}
	In the nondegenerate family of Sec.~\ref{sec:ham}, these identities
	hold for arbitrary multipliers $(N,N^{\mathsf{a}})$. Smearing
	Eqs.~\eqref{eq:tangprop} and~\eqref{eq:timeprop} with test functions
	$(u,w,\eta^{\mathsf{a}},\zeta^{\mathsf{a}})$ and integrating by parts
	directly establishes the closed Poisson-bracket
	algebra~\eqref{eq:retainedalgebra}. Hence the three primary
	constraints $(\pi_N,\pi_{\mathsf{a}}^{(N)})$ and three secondary
	constraints $(\widehat{\mathcal H},\mathcal H_{\mathsf{a}})$ are all
	first class and generate no tertiary constraints, confirming the
	20-dimensional extended phase-space count in Sec.~\ref{sec:ham}.
	
	In the linear Horndeski model of Sec.~\ref{sec:three}, the same residual identities hold prior to imposing $A=0$, but the residual diffeomorphism constraints must be classified in the presence of the physical second-class pair $(\theta_1,\theta_2)=(p_A,\chi)$ whose bracket matrix $\varDelta$ and local inverse $\varDelta^{-1}$ are given in Eq.~\eqref{eq:horphysicalinverse}. For any smeared residual
	constraint $F$, the first-class extension that commutes weakly with
	$(p_A,\chi)$ in the full phase space is
	\begin{equation}
		F^*\coloneqq F-\int\dd^3x\,\dd^3y\,
		[F,\theta_I(x)](\varDelta^{-1})^{IJ}(x,y)\theta_J(y).
		\label{eq:horFirstClassExtension}
	\end{equation}
	Eliminating $(p_A,\chi)$ strongly leaves the Poisson brackets of
	$(h_{ij},\pi^{ij})$ unchanged, and Eqs.~\eqref{eq:tangprop}
	and~\eqref{eq:timeprop} ensure that $\mathcal H_{\rm eff}\weak0$ and
	$\mathcal C_{\mathsf{a}}\weak0$ remain first class under the induced
	Dirac bracket (equivalently, $\widehat{\mathcal H}_{\HH}^*$ and
	$\mathcal H_{\mathsf{a}}^*$ remain weakly closed in the
	20-dimensional extended phase space, confirming the DOF counts in
	Sec.~\ref{sec:three}).
	
	\subsection{Consistency of the $p_A$ evolution and unitary-gauge elliptic check}
	
	We now provide two technical checks omitted from Sec.~\ref{sec:ham}.
	First, consider the gauge-preservation operator acting on scalar
	functions in Eq.~\eqref{eq:ndgaugepres} together with its adjoint
	operator acting on weight-one densities:
	\begin{equation}
		\begin{aligned}
			\mathscr L u&=p^i\D_i u+vu,\qquad v=\tau-\frac{s\rho}{2\alpha},\\
			\mathscr L^\dagger F&=vF-\partial_i(p^i F),
		\end{aligned}
		\label{eq:ndadjoint}
	\end{equation}
	which are paired via integration by parts up to the boundary term
	$\int_{\partial\Omega} u p^i F\,\dd S_i$. At fixed $(h_{ij},\pi^{ij})$,
	variations of $p_A$ in Eq.~\eqref{eq:ndscalar} obey
	$\mathscr L^\dagger\delta p_A=0$, whereas homogeneous lapse
	variations obey $p^i\D_i(\delta N/N)=0$.
	
	Consider a field configuration that satisfies
	$A=\dot A=0$ and $\widehat{\mathcal H}=0$ on each time slice by
	solving Eqs.~\eqref{eq:rhoODE} and~\eqref{eq:ndgaugepres}, while
	$(h_{ij},\pi^{ij})$ obey the Hamilton equations of the retained
	Hamiltonian~\eqref{eq:retainedH} evaluated at $A=0$. Define the
	possible mismatch in the evolution equation of $p_A$ by
	\begin{equation}
		F_R\coloneqq\dot p_A-[p_A,H_{\rm c}]\big|_{A=0}.
		\label{eq:ndresidual}
	\end{equation}
	Since $\delta_{p_A}\mathcal H_{\mathsf{a}}=\partial_{\mathsf{a}} A\,\delta p_A=0$
	on $A=0$, the evolution of $\mathcal H_{\mathsf{a}}$ is unaffected
	by $F_R$, and Eq.~\eqref{eq:tangprop} yields
	$\dot{\mathcal H}_{\mathsf{a}}=\mathcal H_{\mathsf{b}}\partial_{\mathsf{a}} N^{\mathsf{b}}+\partial_{\mathsf{b}}(N^{\mathsf{b}}\mathcal H_{\mathsf{a}})$
	on $\widehat{\mathcal H}=A=0$, preserving $\mathcal H_{\mathsf{a}}=0$
	in time. For the scalar constraint~\eqref{eq:ndscalar}, we have
	$\delta_{p_A}\widehat{\mathcal H}=\mathscr L^\dagger\delta p_A$, so
	the chain rule gives
	\begin{equation}
		0=\dot{\widehat{\mathcal H}}=
		[\widehat{\mathcal H},H_{\rm c}]\big|_{A=0}+\mathscr L^\dagger F_R.
		\label{eq:ndresidualprop}
	\end{equation}
	Because $[\widehat{\mathcal H},H_{\rm c}]\big|_{A=0}=0$ on
	$\widehat{\mathcal H}=\mathcal H_{\mathsf{a}}=0$ by
	Eq.~\eqref{eq:retainedalgebra}, and because $v=-b=-p^i\D_i\ln N$ on
	any solution of Eq.~\eqref{eq:ndgaugepres},
	Eq.~\eqref{eq:ndresidualprop} reduces to the homogeneous first-order
	differential equation
	\begin{equation}
		\begin{aligned}
			\mathscr L^\dagger F_R&=-\frac{1}{N}\partial_i(Np^i F_R)=0,\\
			p^i\D_i f_R+(H_\phi+b)f_R&=0,\qquad f_R\coloneqq F_R/q.
		\end{aligned}
		\label{eq:ndresidualtransport}
	\end{equation}
	When the boundary values $\rho_0$ on $z=z_0$ evolve according
	to Eq.~\eqref{eq:inheritedRho}, one has $F_R=0$ on $z=z_0$ at all
	times, and Eq.~\eqref{eq:ndresidualtransport} then enforces $F_R=0$
	everywhere along the integral curves. The retained
	Hamilton equations are thus completely consistent with the reduced
	spatial-gauge dynamics.
	
	Second, for the timelike unitary-gauge comparison in
	Sec.~\ref{sec:ham} with parameters~\eqref{eq:example}, denote the
	linearized lapse operator by
	$\mathscr M_{\ug}u\coloneqq\delta_N\mathcal C_{\ug}$ for
	$u=\delta N$. On a bounded region $\Omega$ with
	$u|_{\partial\Omega}=0$, integration by parts gives
	\begin{equation*}
		\int_\Omega\dd^3x\,u\,\mathscr M_{\ug}u
		=-2B\int_\Omega\dd^3x\,Nq\,\D_i(u/N)\D^i(u/N).
	\end{equation*}
	For $B>0$, $N>0$, and positive-definite $h_{ij}$, the
	right-hand side vanishes if and only if $u\equiv0$. Hence
	$\mathscr M_{\ug}$ is invertible under this boundary condition,
	confirming that $(\pi_N,\mathcal C_{\ug})$ form a second-class pair
	and remove one DOF in the timelike unitary gauge.
	
	\section{Poisson brackets for the Horndeski reduction}\label{app:brackets}
	
	In this appendix we derive the Poisson brackets~\eqref{eq:CC}
	and~\eqref{eq:mixedbracket} used in Sec.~\ref{sec:three} on the
	12-dimensional metric phase space obtained after eliminating the
	algebraic pair $(p_A,\chi)$, working with the spatial-gauge
	Lagrangian~\eqref{eq:horK}--\eqref{eq:horU} and dropping boundary
	terms for localized smearing functions.
	
	\subsection{Scalar self-bracket and mixed gauge-preservation bracket}
	
	We first verify the scalar constraint self-bracket~\eqref{eq:CC}.
	Define the potential functional
	$V[N]\coloneqq\int\dd^3x\,NqU_\HH$. Varying the three terms in
	Eq.~\eqref{eq:horU} with $p^i=h^{ij}p_j$ and
	$\delta H_{ij}=-p_k\delta\Gamma^k{}_{ij}$ isolates all terms carrying
	derivatives of the lapse:
	\begin{equation}
		\left.\frac{\delta V[N]}{\delta h_{ij}}\right|_{\D N,\D\D N}
		=q\left[\frac{1}{2}M^{ij,kl}\D_k\D_l N
		-\gamma S^{ij}p^k\D_k N\right].
		\label{eq:potentialvariation}
	\end{equation}
	Since $\delta\mathcal C[N]/\delta\pi^{ij}=2NK_{ij}$ and
	$2\pi^{ij}=qM^{ij,kl}K_{kl}$, antisymmetrizing the second-derivative
	terms in $[\mathcal C[u],\mathcal C[v]]$ and integrating by parts
	yields $h^{ij}\mathcal C_j$, while the first-derivative term gives
	$-2\gamma q K_{ij}S^{ij}p^k\D_k N=Jp^k\D_k N$. Equation~\eqref{eq:CC}
	therefore holds for an arbitrary spatial metric $h_{ij}$.
	
	Next, to compute the mixed bracket
	$[\mathcal C_\phi,\mathcal C[N]]$ with
	$\mathcal C_\phi=\mathcal C_z+J$, we evaluate the two contributions
	separately. Because $\mathcal C_z$ generates coordinate translations
	along the fixed direction $\partial_z$ (distinct from the
	metric-dependent direction $p^i\partial_i$), the spatial
	diffeomorphism identity prior to imposing $\mathcal C\weak0$ gives
	\begin{equation}
		\big[\mathcal C_z,\mathcal C[N]\big]
		=\mathcal C\partial_z N
		+\frac{\delta\mathcal C[N]}{\delta\phi},
		\label{eq:CzDirect}
	\end{equation}
	where $\delta/\delta\phi$ denotes the functional derivative
	with respect to the fixed profile $\phi=z$. Introducing
	\begin{equation}
		P^i\coloneqq\frac{\partial\mathcal{L}_{\HH,\sg}}{\partial p_i},\qquad
		T^{ij}\coloneqq\frac{\partial\mathcal{L}_{\HH,\sg}}{\partial H_{ij}},
		\label{eq:LH}
	\end{equation}
	evaluated at fixed $K_{ij}$ (treating $p_i$ and $H_{ij}$ as
	independent), we find $T^{ij}=-2\gamma S^{ij}$ and
	$\D_j T^{ij}=2\gamma\R^{ij}p_j$. Because the implicit dependence of
	$K_{ij}(h,\pi,\phi)$ on $\phi$ cancels in the Legendre transform, we
	obtain
	\begin{equation}
		\frac{\delta\mathcal C[N]}{\delta\phi}
		=\D_i(NqP^i)-\D_i\D_j(NqT^{ij}),
		\label{eq:formalphi}
	\end{equation}
	where covariant derivatives act on weight-one tensor densities
	(e.g., $\D_i(qV^i)=\partial_i(qV^i)$). Grouping terms by the order of
	derivatives acting on $N$ yields
	\begin{equation}
		\begin{aligned}
			\big[\mathcal C_z,\mathcal C[N]\big]\big|_{\D\D N}
			&=2\gamma qS^{ij}\D_i\D_j N,\\
			\big[\mathcal C_z,\mathcal C[N]\big]\big|_{\D N}
			&=\mathcal C\partial_z N
			+q\gamma\big[-p^i(\R+D_K)+4(K^2 p)^i
			-4K(Kp)^i\big]\D_i N,
		\end{aligned}
		\label{eq:CzGradient}
	\end{equation}
	with $D_K=K_{ij}K^{ij}-K^2$.
	
	For the $J=-2\gamma qK_{ij}S^{ij}$ contribution, the metric Hamilton
	equations combined with Eq.~\eqref{eq:potentialvariation} and
	$\dot H_{ij}=-p_k\dot\Gamma^k{}_{ij}$ (using $\dot h_{ij}=2NK_{ij}$)
	give the lapse-derivative parts
	\begin{equation}
		\begin{aligned}
			\dot K_{ij}\big|_{\D N,\D\D N}
			&=\D_i\D_j N
			-2\gamma(M^{-1}S)_{ij}p^k\D_k N,\\
			\dot H_{ij}\big|_{\D N}
			&=-p^k\big(K_{jk}\D_i N+K_{ik}\D_j N
			-K_{ij}\D_k N\big).
		\end{aligned}
		\label{eq:KHandN}
	\end{equation}
	Substituting Eq.~\eqref{eq:KHandN} into $[J,\mathcal C[N]]$ gives
	\begin{equation}
		\begin{aligned}
			\big[J,\mathcal C[N]\big]\big|_{\D\D N}
			&=-2\gamma qS^{ij}\D_i\D_j N,\\
			\big[J,\mathcal C[N]\big]\big|_{\D N}
			&=q\left\{\gamma\big[-4(K^2 p)^i+4K(Kp)^i+2D_K p^i\big]
			+4\gamma^2(SM^{-1}S)p^i\right\}\D_i N,
		\end{aligned}
		\label{eq:Jdot}
	\end{equation}
	where $SM^{-1}S\coloneqq S^{ij}(M^{-1})_{ij,kl}S^{kl}$. Adding
	Eqs.~\eqref{eq:CzGradient} and~\eqref{eq:Jdot}, all second
	derivatives $\D_i\D_j N$ as well as the $(K^2 p)^i$ and $K(Kp)^i$
	terms cancel identically, leaving
	\begin{equation}
		\begin{aligned}
			&\mathcal C\partial_z N+\big[-q\gamma(\R-D_K)
			+4q\gamma^2 SM^{-1}S\big]p^i\D_i N\\
			&\qquad=\mathcal C\partial_z N-q\mathscr D\,p^i\D_i N.
		\end{aligned}
		\label{eq:masterCancellation}
	\end{equation}
	Collecting the remaining terms without derivatives of $N$ into the
	local density
	\begin{equation*}
		\mathcal F(x)\coloneqq\big[\mathcal C_\phi(x),\mathcal C[1]\big]
		=\int\dd^3y\left[
		\frac{\delta\mathcal C_\phi(x)}{\delta h_{ij}(y)}
		\frac{\delta\mathcal C[1]}{\delta\pi^{ij}(y)}
		-\frac{\delta\mathcal C_\phi(x)}{\delta\pi^{ij}(y)}
		\frac{\delta\mathcal C[1]}{\delta h_{ij}(y)}\right]
	\end{equation*}
	establishes Eq.~\eqref{eq:mixedbracket} prior to imposing
	$\mathcal C\weak0$.
	
	On the constraint surface~\eqref{eq:horGaugeConstraints}, using
	Eq.~\eqref{eq:horlapse}, the mixed-bracket operator
	$\mathcal E[u]=\mathcal F u-q\mathscr D\,p^i\D_i u$ can be rewritten
	as $\mathcal E[u]=-q\mathscr D N p^i\D_i(u/N)$. Together with the
	weak vanishing of Eq.~\eqref{eq:CC}, the nonvanishing derivative
	operator $-q\mathscr D\,p^i\D_i$ (for $\mathscr D\ne0$ and modes with
	$p^i\partial_i\ne0$) confirms that $(\mathcal C,\mathcal C_\phi)$
	form a second-class pair, without requiring an inverse of the
	self-bracket $[\mathcal C_\phi,\mathcal C_\phi]$.
	
	\subsection{Planar reduction and boundary terms}
	
	It is also instructive to examine the planar reduction $\phi=z$ and
	$h_{ij}=\operatorname{diag}(e^{2u},e^{2v},e^{2w})$ with all fields
	depending only on $z$. Introducing the conjugate momenta
	$P_u=2h_{xx}\pi^{xx}$ (and similarly for $v,w$), we have
	$q=e^{u+v+w}$, $s=e^{-2w}$,
	\begin{equation}
		\begin{aligned}
			\mathcal C_z&=P_u u'+P_v v'+P_w w'-P_w',\\
			\mathcal C&=\mathcal C_{\mathrm{kin}}-qU_\HH ,
		\end{aligned}
	\end{equation}
	where a prime denotes $\partial_z$. Direct functional
	differentiation in this sector yields
	\begin{equation}
		\begin{aligned}
			\big[\mathcal C[\eta],\mathcal C[\zeta]\big]
			&=\int\dd z\,(\eta\zeta'-\zeta\eta')s\mathcal C_\phi,\\
			\big[\mathcal C_\phi,\mathcal C[N]\big]
			&=N\mathcal F+N'(\mathcal C-qs\mathscr D),
		\end{aligned}
		\label{eq:planarbracket}
	\end{equation}
	with all $N''$ and $N'''$ coefficients vanishing identically. Since
	$\partial_z N=N'$ while $p^i\D_i N=sN'$, the coefficient
	$\mathcal C-qs\mathscr D$ agrees with Eq.~\eqref{eq:mixedbracket}
	exactly.
	
	Finally, this planar specialization illustrates why our
	Hamiltonian analysis drops boundary terms. Even when
	$\delta u=\delta v=\delta w=0$ at the endpoints of a finite interval
	$I$, varying the potential part of $\mathcal C[N]$ generates the
	boundary term
	\begin{equation*}
		\left[2NqsE(\delta u'+\delta v')\right]_{\partial I}.
	\end{equation*}
	Adding a Gibbons--Hawking-type boundary term
	$-[2NqsE(u'+v')]_{\partial I}$ cancels the derivative variations
	$\delta u',\delta v'$, but leaves a residual lapse variation
	$-[2qsE(u'+v')\delta N]_{\partial I}$. A Hamiltonian formulation on a
	finite region therefore requires explicit boundary conditions
	controlling $\delta N$, which lies outside the local analysis
	performed here.

	\providecommand{\href}[2]{#2}\begingroup\raggedright\endgroup

\end{document}